%% file: 0_main.tex
\documentclass[acmsmall]{acmart}

\setcopyright{cc}
\setcctype{by}
\acmJournal{PACMHCI}
\acmYear{2026}
\acmVolume{10}
\acmNumber{8}
\acmArticle{ISS028}
\acmMonth{11}
\acmDOI{10.1145/3859340}

\AtBeginDocument{%
  \providecommand\BibTeX{{%
    \normalfont B\kern-0.5em{\scshape i\kern-0.25em b}\kern-0.8em\TeX}}}

\usepackage{caption}
\usepackage{float}

\usepackage{subcaption}
\usepackage{graphicx}

\begin{document}


\title{Beyond Knowledge Transfer: Non-Human Embodiment for Environmental Education}

\author{Htet Htet June Han}
\orcid{0009-0002-8411-4306}
\email{hhjunehan@u.nus.edu}
\affiliation{%
  \institution{National University of Singapore}
  \city{Singapore}
  \country{Singapore}
}

\author{Qi Zhen Hwang}
\orcid{0009-0001-7791-2396}
\email{hwangqizhen@u.nus.edu}
\affiliation{%
  \institution{National University of Singapore}
  \city{Singapore}
  \country{Singapore}
}

\author{Zhao Weidong}
\orcid{0009-0002-7200-0248}
\email{e1518642@u.nus.edu}
\affiliation{%
  \institution{National University of Singapore}
  \city{Singapore}
  \country{Singapore}
}

\author{Mou Qi Teo}
\orcid{0009-0009-1348-890X}
\email{teomouqi@u.nus.edu}
\affiliation{%
  \institution{National University of Singapore}
  \city{Singapore}
  \country{Singapore}
}

\author{Runze Cai}
\orcid{0000-0003-0974-3751}
\email{runze.cai@u.nus.edu}
\affiliation{%
  \department{Synteraction Lab, School of Computing}
  \institution{National University of Singapore}
  \city{Singapore}
  \country{Singapore}
}

\author{Anand Bhojan}
\orcid{0000-0001-8105-1739}
\email{dcsab@nus.edu.sg}
\affiliation{%
  \department{Computer Science}
  \institution{National University of Singapore}
  \city{Singapore}
  \country{Singapore}
}

\input{1_abstract_final}


\received{July 2026}
\received[revised]{September 2026}
\received[accepted]{October 2026}

\maketitle

\input{2_Introduction_final}
\input{3_RelatedWorksV2_final}
\input{4_VR_SystemDesignV2_final}
\input{5_Implementation_final}

\input{6_EvaluationMethod_final}
\input{7_EvaluationResultsV3_final}
\input{8_DiscussionV2_final}
\input{9_ConclusionV2_final}

\input{10_Acknowledgements}

\bibliographystyle{ACM-Reference-Format}
\bibliography{12_ReferencesList}

\input{11_Appendices}

\end{document}

%% file: 1_abstract_final.tex
\begin{abstract}
Effective conservation education must communicate ecological facts while also making distant environmental threats personally meaningful. Virtual reality (VR) may support this goal by allowing learners to experience such threats from a non-human perspective, yet it remains unclear whether embodied interactive VR primarily improves factual learning, affective engagement, or both. We present EcoShift VR, a dual-ecosystem experience in which users embody either a Sunda pangolin facing pollution and poaching or a blue shark facing pollution and bycatch. We evaluated EcoShift VR in a controlled $2\times2$ between-subjects study ($N=40$) comparing Medium (embodied interactive VR vs. lecture-style informational video) and Ecosystem (terrestrial vs. marine). As the media differed jointly in immersion, embodiment, agency, and interaction, their individual contributions cannot be isolated. 

All four conditions showed significant within-group factual knowledge gains after Holm--Bonferroni correction across the four paired comparisons, with no significant Medium effect on knowledge gain. Before multiplicity correction, 10 of the 13 Medium effects were statistically significant and favored embodied interactive VR, including nature connectedness, state empathy, perceived environmental awareness, and several curiosity and inquisitiveness measures. After Holm--Bonferroni adjustment across the 13 Medium comparisons, only the three state-empathy subscales (affective, cognitive, and associative) and the post-experience domain-specific curiosity composite remained statistically significant. 

A secondary within-condition analysis also identified a significant increase in nature connectedness for VR--Marine ($p_{\mathrm{Holm}}=.0053$), although the overall Medium effect on nature connectedness did not survive correction. Other initially significant Medium effects were similarly attenuated after adjustment, while environmental-attitude gains remained directionally favorable to VR but inconclusive. These findings suggest that the broader embodied interactive VR experience can complement conventional environmental education, particularly by supporting empathy and conservation-oriented curiosity alongside factual learning.
\end{abstract}

%% file: 2_Introduction_final.tex
\section{Introduction}

Environmental education aims to develop learners' understanding of ecological systems, biodiversity, and the human activities that influence environmental sustainability and conservation outcomes \cite{monroe2007framework}. Conservation education, therefore, aims not only to communicate ecological knowledge, but also to strengthen learners' identification with species and ecosystems, supporting emotional engagement that motivates conservation action \cite{Young2018, Gossa2024}. This creates an interaction design challenge for HCI: educational systems must support not only awareness, but also empathy, identification, and curiosity that make conservation issues feel personally relevant.
Conventional educational media address part of this challenge. Lectures, text, and informational videos can efficiently communicate species facts, threat mechanisms, and conservation messages \cite{schultz2002ins, mayer2009multimedia, fiorella2019learning}. However, they usually position learners as external observers: users watch an animal, hear about a threat, and receive information about what is happening elsewhere. For HCI and immersive media research, the design opportunity is to understand how interaction can change the learner's relationship to the represented subject.

Virtual reality (VR) offers a promising design mechanism because it can shift environmental education from observation to situated participation. Rather than only showing learners an animal under threat, VR can place them inside a scenario where movement, viewpoint, agency, and feedback are organized around the animal's position. In non-human embodiment experiences, this shift becomes more specific: learners temporarily inhabit the body, movement constraints, and vulnerability of a non-human subject \cite{kilteni2012embodiment,zhou2026wolfborn,Zhang2024}. Prior work suggests that embodied environmental experiences can increase presence, empathy, nature connectedness, and conservation-oriented engagement \cite{ahn2016experiencing,pimentel2022wildlife,spangenberger2024compassion}.

Yet the value of embodied interactive VR should not be treated as automatic. Immersion may increase emotional salience, but it can also compete with attention to factual information \cite{makransky2021camil}. Many environmental VR systems also focus on a single species, ecosystem, or issue, such as forests, coral reefs, climate change field trips, or individual animal species \cite{markowitz2018vr,zec2017tree,Zhang2024}. Prior work therefore leaves unclear whether non-human embodiment primarily supports factual learning, affective engagement, motivational engagement, or some combination of these outcomes, and how these effects vary across ecological contexts.

We thus pose two research questions to guide our study of non-human embodiment in environmental education:
\begin{itemize}
    \item \textbf{RQ1:} How does virtual reality perspective taking (VRPT) with non-human embodiment influence users' factual knowledge, environmental attitudes, empathy, nature connectedness, and inquisitiveness compared to lecture-style informational video?
    \item \textbf{RQ2:} How do the effects of VRPT with non-human embodiment vary across terrestrial wildlife and marine biodiversity contexts?
\end{itemize}

To examine this gap, we developed EcoShift VR, a dual-ecosystem VR experience for studying non-human embodiment in environmental education. EcoShift VR includes two parallel scenarios centered on threatened animals whose conservation issues are often distant from everyday human experience: a terrestrial experience in which users embody a Sunda pangolin facing pollution and poaching, and a marine experience in which users embody a blue shark facing pollution and bycatch. Each experience is grounded in a concrete threat: pangolins remain among the world's most trafficked mammals \cite{iucn2025pangolin}, and sharks continue to face large-scale risks from targeted fishing and bycatch \cite{sharkguardian2024}. 

A key contribution of EcoShift VR is its cross-ecosystem design, which examines whether patterns associated with non-human embodiment in one environmental context are also observed in a substantially different one. The terrestrial and marine scenarios differ in habitat, locomotion, species morphology, and species-specific conservation threat, while preserving a parallel educational structure involving species information, environmental degradation, human-caused threats, and conservation messaging. Comparing these two contexts therefore allows the study to distinguish context-specific responses from patterns that are consistent across the two tested ecological settings. This design allows us to examine non-human embodiment as part of a broader embodied interactive approach to helping learners understand and relate to conservation issues.

We evaluated EcoShift VR through a controlled $2 \times 2$ between-subjects study ($N=40$) comparing Medium (embodied interactive VR vs. lecture-style informational video) and Ecosystem (terrestrial vs. marine). The video condition presented comparable factual and conservation content through a passive, non-interactive format, providing a conventional educational baseline for comparison with the broader embodied interactive VR experience. All four experimental conditions showed significant within-condition factual knowledge gains after Holm--Bonferroni correction across the four paired comparisons, but there was no significant Medium effect on knowledge gain. Before multiplicity correction, 10 of the 13 Medium effects were statistically significant and favored embodied interactive VR, including state empathy, nature connectedness, perceived environmental awareness, and several curiosity and inquisitiveness measures. After Holm--Bonferroni adjustment across the 13 Medium-effect tests, only the three state-empathy subscales (affective, cognitive, and associative) and the post-experience domain-specific curiosity composite retained statistically significant VR advantages. Other initially significant Medium effects, including nature connectedness, perceived environmental awareness, general curiosity gain, and overall inquisitiveness, did not survive correction, while environmental-attitude gains remained directionally favorable to VR but statistically inconclusive.

This work makes three contributions: (1) we introduce EcoShift VR as a dual-scenario research probe for studying non-human embodiment across terrestrial and marine conservation contexts; (2) we provide empirical evidence that the relative outcomes of embodied interactive VR and lecture-style informational video differ by outcome type, with no significant Medium difference in factual knowledge gain but stronger effects on several affective and motivational measures, while examining the consistency of these patterns across two ecological settings; and (3) we derive design implications for using first-person embodiment, species-specific movement, and embodied vulnerability in immersive environmental education.

%% file: 3_RelatedWorksV2_final.tex
\section{Related Work}

Our work draws on three areas of prior research: VR perspective taking and non-human embodiment, environmental psychology and empathy-centered conservation learning, and immersive environmental education. Together, these areas motivate our focus on embodied interaction as a mechanism for shaping not only what learners know, but also how they relate to threatened animals and conservation issues.

\subsection{VR Perspective Taking and Non-Human Embodiment}

VR has often been studied as a medium for perspective taking because it can place users inside simulated environments and let them experience events from another point of view. This sense of being situated within an experience can support emotional engagement and empathy, especially when users act within the environment rather than only observe it. At the same time, the claim that VR functions as an automatic "empathy machine" has been challenged: empathy depends on design choices such as narrative framing, agency, interaction, and the user's relationship to the embodied subject \cite{sora2022empathy}. This suggests that VR's value lies not simply in immersion, but in how immersion is structured to support meaningful perspective taking.

Beyond perspective taking, recent HCI research increasingly frames embodiment as an active interaction process rather than a purely visual illusion. Sanchez-Vives and Slater argue that presence arises when sensorimotor contingencies allow users to experience virtual events as if they were occurring in reality, making embodiment a mechanism for shaping cognition and behaviour rather than merely enhancing immersion \cite{sanchezvives2005presence}. More recent work in More-than-Human Design further extends this view by proposing that interactive systems can temporarily reshape human perception to experience the world through non-human capabilities, fostering ecological awareness and cross-species empathy through embodied interaction rather than observation alone \cite{hu2025mth}.

Embodiment research further shows that users can experience agency, body ownership, and presence even when inhabiting non-human forms, provided that coherent sensorimotor feedback supports role alignment \cite{kilteni2012embodiment}. Recent reviews further argue that embodiment depends not only on technical fidelity, but also on the psychological relationship between users and their virtual identity, with avatar representation, perceived likability, and visual congruence all influencing embodiment outcomes \cite{Feijoo2023,deng2025avatar}. In environmental VR, this makes non-human embodiment a specific design problem rather than a visual styling choice: movement, scale, constraints, and feedback must work together to make the non-human perspective legible and meaningful.

Prior work has begun to explore this design space. Foundational studies show that embodying animals in immersive environments can increase Inclusion of Nature in Self and involvement with nature \cite{ahn2016experiencing}. More recent systems such as iStrayPaws demonstrate how first-person animal embodiment and goal-directed interaction can support human--animal empathy \cite{Zhang2024}. However, much of this work examines a single animal, scenario, or ecological context. This leaves open how non-human embodiment functions across different conservation settings and whether its effects depend on the specific animal or habitat being represented.

More recently, Zhou et al.'s Wolfborn extended non-human embodiment beyond visual perspective-taking by introducing pseudo-vocalized embodiment, allowing users to communicate through wolf-like vocalizations rather than human speech \cite{zhou2026wolfborn}. Their findings suggest that embodiment is strengthened when multiple sensory and interaction channels reinforce the non-human identity, leading to greater emotional catharsis and empathy toward the embodied character. Together with systems such as iStrayPaws, Wolfborn suggests that meaningful embodiment arises from coherent interaction design rather than visual immersion alone.

Together, these studies suggest that effective embodiment emerges from coherent interaction across multiple sensory channels—including movement, perception, and communication—rather than visual immersion alone. EcoShift VR adopts this interaction-centric perspective by coupling species-specific locomotion, environmental constraints, and consequence-driven gameplay to reinforce non-human identity.

\subsection{Empathy, Nature Connectedness, and Conservation Learning}

Beyond environmental applications, VR embodiment has repeatedly been shown to influence social attitudes and empathy. For example, embodying users in avatars differing in race has been shown to reduce implicit racial bias through first-person body ownership \cite{peck2013black,banakou2016black}, illustrating how embodied perspective taking can reshape attitudes toward others rather than merely increasing factual understanding. Similar mechanisms have been reported across empathy-oriented VR experiences, where engagement and embodiment mediate emotional responses \cite{schutte2017empathy,martingano2021meta,banakou2018Age}.

Environmental education often aims to do more than communicate facts. Environmental psychology highlights nature connectedness as an important predictor of environmental concern and pro-environmental orientation. The Inclusion of Nature in Self construct captures the extent to which people perceive nature as part of their self-concept \cite{schultz2002ins}, and prior VR studies suggest that immersive nature experiences can strengthen this connection by making environmental issues feel more immediate and personally relevant \cite{ahn2016experiencing,spangenberger2024compassion}.

Empathy-centered design is also relevant because conservation concern often depends on whether people can relate to affected species and ecosystems. Prior work on empathy for animals suggests that people often respond more strongly to individual animals than to abstract species or populations \cite{Young2018,Gossa2024}. This motivates embodied encounters with specific non-human subjects, where learners experience environmental threats from the perspective of an individual animal rather than encountering biodiversity loss only as a general issue.

These findings suggest that affective and relational outcomes are central to conservation learning, but they also highlight a measurement challenge. Factual knowledge, environmental attitudes, empathy, nature connectedness, and curiosity are related but distinct outcomes. A system may communicate facts effectively without changing how learners identify with or care about the subject. Our study therefore separates factual knowledge from affective and motivational outcomes to examine where embodied interactive VR adds value relative to lecture-style informational video.

\subsection{Immersive Environmental Education and Outcome Comparisons}

VR has been widely explored for environmental and sustainability education, including climate change education, ocean acidification, biodiversity loss, pro-environmental dietary change, conservation fundraising, and long-term environmental attitudes \cite{cosio2023vr,Markowitz2021,markowitz2018vr,plechata2022diet,nelson2020fundraising,ahn2014embodied,slater2024timetravel}. These systems often use immersion to make large-scale or distant environmental processes more concrete, personal, and emotionally salient.

However, evidence for VR's educational advantage remains mixed. The Cognitive Affective Model of Immersive Learning suggests that immersive media can increase presence and affective engagement, but may also impose cognitive load that competes with factual processing \cite{makransky2021camil}. Similarly, classroom-oriented XR studies show that transferring traditional instructional content into VR does not guarantee better learning outcomes \cite{Meissner2024}. This indicates that VR should not be evaluated as a general-purpose upgrade to conventional education; instead, its value depends on which outcomes the experience is designed to support. Meta-analytic evidence likewise suggests that immersive technology reliably increases Presence, although greater technological immersion does not necessarily translate directly into improved learning outcomes \cite{cummings2016presence}. More recent reviews similarly conclude that VR consistently enhances emotional empathy but demonstrates less consistent advantages for cognitive outcomes, particularly when experiences rely on passive 360° video rather than interactive embodied experiences \cite{martingano2021meta}.

Prior research suggests that embodiment is best understood as an active interaction mechanism rather than a display property. While passive immersive viewing can evoke a sense of spatial presence, active participation—through movement, foraging, threat avoidance, and survival-oriented tasks—can make environmental consequences more personally meaningful. Within HCI, presence, body ownership, agency, and sensorimotor coherence have been identified as key components of embodied experience, enabling users to extend psychological identification beyond human avatars toward non-human entities.

Despite these advances, important gaps remain in environmental VR research. Many existing studies focus on a single ecosystem, species, or conservation issue, making it difficult to distinguish context-specific effects from broader embodiment mechanisms. Furthermore, relatively few studies have examined whether non-human embodiment generalizes across different conservation settings or directly compared interactive embodied VR with instructional media presenting comparable factual and conservation content.

EcoShift VR addresses these gaps through a $2\times2$ study crossing Medium (embodied interactive VR versus lecture-style instructional video) and Ecosystem (terrestrial versus marine). By employing parallel pangolin and shark experiences, we examine non-human embodiment as an interaction mechanism across conservation contexts. This design enables us to investigate whether embodied interactive VR primarily benefits factual learning, affective engagement, or motivational outcomes--including empathy, nature connectedness, and curiosity--and whether these effects remain consistent across distinct ecological
settings.

%% file: 4_VR_SystemDesignV2_final.tex
\section{System and Interaction Design}

\begin{figure}[h]
    \centering
    \includegraphics[width=0.60\textwidth, height=0.55\textheight]{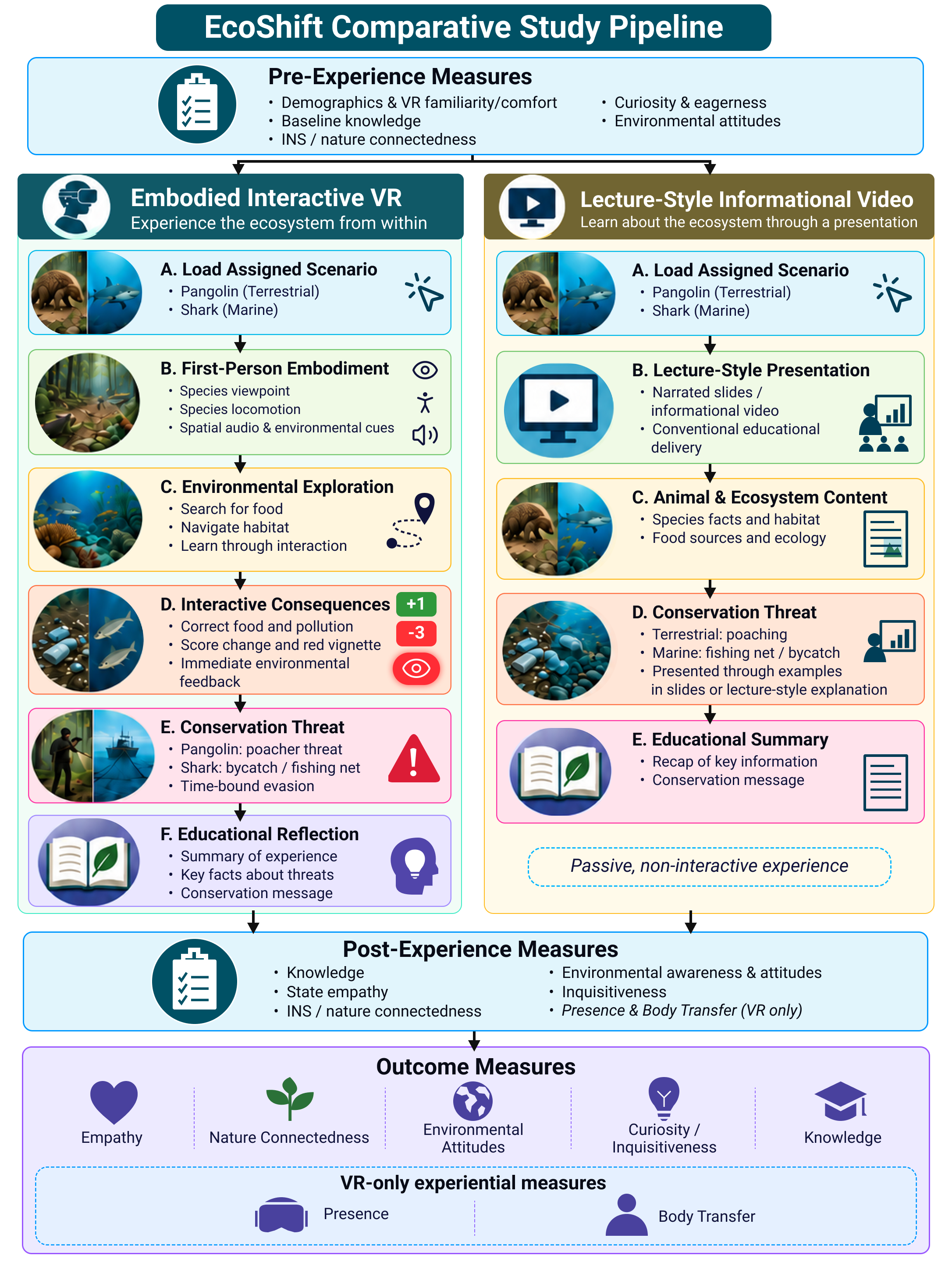}
    \captionsetup{font=scriptsize}
    \caption{\textbf{The EcoShift Comparative Study Pipeline}. Both conditions presented corresponding species, ecosystem, threat, and conservation content. The VR condition additionally incorporated first-person embodiment, interaction, and immediate environmental consequences, whereas the lecture-style video condition was passive and non-interactive.}

    \Description{A flow diagram comparing the two experimental treatments. Both branches begin with pre-experience measures and an assigned terrestrial pangolin or marine shark scenario. The VR branch includes first-person embodiment, environmental exploration, interactive consequences, species-specific threats, and educational reflection. The video branch presents corresponding species and conservation content through a passive lecture-style presentation. Both branches lead to the same post-experience outcome measures, with Presence and Body Transfer measured only for VR
    participants.}
        
    \label{fig:interaction_pipeline}
\end{figure}

EcoShift was designed as a comparative environmental-education system with two delivery modes: an embodied interactive VR experience and a lecture-style informational video. Both conditions addressed parallel species and conservation content across two ecological contexts---terrestrial (Sunda pangolin) and marine (blue shark)---while differing in how participants encountered that content. As illustrated in Figure~\ref{fig:interaction_pipeline}, the VR condition presented environmental information through first-person movement, interaction, and experiential consequences, whereas the video condition presented corresponding information through a passive narrated slide-based presentation.

\subsection{Embodied Interactive VR}

The VR condition translated environmental information into a first-person, species-specific experience. Participants embodied either a Sunda pangolin in a terrestrial environment or a blue shark in a marine environment and progressed through a common interaction structure adapted to the movement and threats of each species, designed to support perspective-taking through action. Alongside experiential learning through interaction, the system used contextual UI panels to communicate explicit factual information about the embodied animal and the environmental issues encountered during the scenario.

\begin{itemize}
    \item \textbf{Embodiment and Perception:} 
    Upon entering the environment, participants experienced the scenario from a species-specific viewpoint. Rather than rendering a full virtual body, which would require maintaining consistency between the user's physical movements and the morphology and motion of a substantially different virtual animal, EcoShift Embodiment was conveyed through camera position, locomotion, spatial audio, and environmental cues, contrasting the low, ground-based horizontal crawling of the pangolin with the omnidirectional, volumetric swimming of the shark. Prior work shows that visuomotor inconsistencies can alter motor behavior and body-ownership responses, while discontinuities in virtual body representation can reduce embodiment \cite{bagce2011visuomotor,caola2018visuomotor,seinfeld2020visuomotor}.
    
    \item \textbf{Contextual Knowledge Presentation:}
    Factual information was delivered through \textbf{in-world UI panels} distributed throughout the experience, interleaving explicit instruction with exploration, interaction, and threat events. Each scenario contained 24 UI panels spanning species information, environmental knowledge, interaction guidance, feedback, and conservation content.

	In the \textbf{terrestrial condition}, panels introduced the Sunda pangolin's conservation status and native range, insect-based diet, feeding adaptations	(e.g., strong claws and a long tongue), ecological role in regulating insect populations, and the role of burrows in shelter and soil aeration. Subsequent panels explained habitat degradation and human litter, the pangolin's specialized diet and vulnerability to food-source disruption, harms associated with plastic ingestion, and conservation threats including poaching, illegal	wildlife trade, demand for scales and body parts, and population decline.

	In the \textbf{marine condition}, panels introduced the blue shark's diet, feeding behavior, and long-distance movement, and then presented information about discarded fishing	gear, ghost nets, and bycatch. Additional panels explained marine litter and plastic ingestion, accumulation of microplastics and heavy metals, biomagnification, and associated digestive and reproductive harms. Later panels addressed commercial fishing noise, trawling and fishing-net bycatch, fishing-related mortality, and actions that can reduce bycatch.
    
    The panels were presented at contextually relevant points immediately before, during, or after the corresponding interaction. Thus, knowledge acquisition in	the VR condition combined explicit textual instruction with first-person exploration and action-contingent environmental consequences.
    
    \item \textbf{Environmental Exploration and Interactive Consequences:} 
    During the foraging phase, participants navigated the habitat and used controller input to consume food. Consuming appropriate food produced positive feedback ($+1$), whereas ingesting polluted objects produced a score penalty ($-3$), a red contamination vignette, and accompanying sensory feedback. These interactions connected the factual information introduced through the UI panels with immediate action-contingent environmental consequences.

    \item \textbf{Conservation Threat:} 
    Following the foraging and exploration phase, the experience introduced a time-bound, species-specific climax: a poacher for the pangolin or bycatch threat for the shark. The interaction paradigm instantly shifts from exploration to urgent evasion. The user must leverage their embodied locomotion to hide or flee before time expires. Unlike the foraging phase, this climax features definitive outcomes (escape or capture) without retries, providing a distinct conclusion to the threat sequence before the subsequent educational reflection.

    \item \textbf{Educational Reflection:} 
    Following the interactive sequence, the final UI panels returned participants to the broader conservation context of the events they had experienced. In the terrestrial condition, the concluding panels reinforced the role of illegal wildlife trade, demand for pangolin body parts, and population decline. In the marine condition, the concluding panels connected capture in fishing nets to the broader problem of bycatch and presented actions for reducing this threat, such as choosing sustainably sourced seafood and supporting shark-safe fishing practices. These panels linked the preceding first-person interactions to explicit conservation information before the experience concluded.
\end{itemize}

Where possible, explicit factual content presented through VR UI panels was matched by corresponding narrated information in the lecture-style videos; for example, both media described species-specific feeding behavior,
pollution-related consequences, and the principal conservation threat for the assigned ecosystem. This combination of contextual guidance and active exploration follows prior educational VR work, emphasizing the need to balance instructional scaffolding with learner autonomy \cite{anand2024guidance}.

Representative gameplay screen captures from both VR scenarios are provided in Appendix~\ref{app:treatment_materials}, Figure~\ref{fig:app_vr_gameplay}.

Representative VR instructional UI panels are provided in Appendix~\ref{app:treatment_materials}, Figure ~\ref{fig:app_vr_panels}.

\subsection{Lecture-Style Informational Video}

The comparison condition used a passive, non-interactive lecture-style video constructed from narrated educational slides. Separate terrestrial and marine videos presented information about the same focal species and conservation themes as the corresponding VR conditions. The terrestrial video lasted approximately 9~min~40~s, while the marine video lasted approximately 11~min~30~s. Both combined narration with on-screen text, photographs, illustrations, and informational graphics; conservation threats were explained through examples in the slides rather than experienced as interactive events.

For the \textbf{terrestrial condition}, the presentation introduced the Sunda pangolin and described its physical characteristics, habitat, diet, feeding adaptations, and ecological role. It then explained habitat degradation and human litter, including the consequences of plastic ingestion and the pangolin's dependence on specialized food sources. The threat component addressed poaching, why pangolins are targeted, encounters with poachers, the illegal wildlife trade, population decline, and the role of burrows as refuges. The presentation concluded with conservation information and examples of actions that can support pangolin protection.

For the \textbf{marine condition}, the presentation introduced the blue shark, its geographic range, physical characteristics, habitat, diet, feeding behavior, and ecological role in pelagic food webs. It then addressed habitat degradation and marine litter, including plastic ingestion and contaminant accumulation. The threat component explained fishing-related mortality, fishing nets and longline bycatch, overfishing and exploitation, and the consequences of capture for blue sharks. The presentation additionally covered population pressures and concluded with conservation information, including reducing plastic waste, avoiding shark products, supporting sustainable seafood choices, and strengthening marine protection.

Unlike the VR condition, participants did not navigate the environment, forage, receive action-contingent feedback, or actively evade threats. Environmental consequences and conservation threats were instead communicated through narrated examples, slide imagery, and explanatory text, preserving the video condition as a passive, non-interactive educational baseline.

Representative lecture-style video slides are provided in Appendix~\ref{app:treatment_materials}, Figure ~\ref{fig:app_video_slides}.

\subsection{Information Comparability Across Conditions}

The two media were designed to provide comparable factual and conservation content while differing in delivery. Content was mapped across corresponding stages of the study pipeline. Species characteristics, habitat, diet, and ecological roles presented through VR UI panels and exploration were covered explicitly in the lecture-style videos. Pollution and its consequences, which participants encountered through action-contingent feedback in VR, were explained through narrated slide examples in the video condition. Likewise, the terrestrial poaching threat and the marine fishing-net/bycatch threat were presented in both media: VR participants encountered these threats through active avoidance, whereas video participants received explanations and visual examples through the presentation. Both conditions concluded with explicit information about the relevant conservation problem and conservation actions.

The comparison therefore aimed to hold the principal factual topics and conservation themes approximately constant rather than to match the treatments word-for-word or in duration. The terrestrial and marine videos differed in length (approximately 9~min~40~s and 11~min~30~s, respectively), reflecting differences in the amount of species- and ecosystem-specific material presented. More importantly, the conditions were not equivalent with respect to immersion, first-person embodiment, agency, or interaction: these features were jointly present in the VR condition and absent from the passive video condition. Consequently, observed differences between conditions should be attributed to the broader \emph{embodied interactive VR experience} rather than to embodiment, immersion, or interaction independently.

%% file: 5_Implementation_final.tex
\section{Implementation}
EcoShift VR was developed in Unity3D and deployed as a standalone application on Meta Quest 2 and Meta Quest 3 headsets. Both headset models were used to accommodate the standalone VR hardware available during data collection. The same application build, interaction sequence, controller mappings, and educational content were used across both devices; the headset model was, therefore, not manipulated as an experimental factor. The system supports first-person non-human embodiment through species-specific locomotion, environmental interactions, and real-time feedback, while maintaining VR comfort through smooth locomotion, 15\textdegree{} snap rotation, and a persistent XR Origin across scenes. To ensure stable standalone performance, the application uses lightweight assets and optimized runtime processing for interactive environmental behaviors. The EcoShift VR implementation is available in the
project repository~\cite{han_ecoshift_github}. Table~\ref{tab:implementation_details} summarizes the main implementation components.

\begin{table}[h]
\centering
\caption{Implementation Details}
\label{tab:implementation_details}
\small
\setlength{\tabcolsep}{4pt}
\begin{tabular}{ll}
\hline
\textbf{Implementation Area} & \textbf{Technical Approach} \\
\hline
\textbf{Hardware \& Platform} & Meta Quest 2 \& 3; standalone APK deployment \\
\textbf{Engine \& Optimization} & Unity3D, Burst Compiler, C\# Job System for multi-entity AI \\
\textbf{Player Controller} & Persistent XR Origin, smooth locomotion, 15\textdegree{} snap rotation \\
\textbf{Visuals \& Feedback} & Low-poly assets, post-processing stack (vignette distortion) \\
\textbf{Mechanics \& Logic} & Score-gated scene transitions, self-recovering item spawners \\
\hline
\end{tabular}
\end{table}

%% file: 6_EvaluationMethod_final.tex
\section{Comparative Study: embodied interactive VR versus Lecture-Style Video}

\subsection{Participants}
Forty participants were recruited primarily from a university community. Participants were predominantly university students with diverse academic backgrounds, including computing, engineering, science, nursing, and the arts. Among the 37 participants who provided a numeric age, ages ranged from 18 to 59 years ($M = 24.5$, $SD = 8.2$); three participants provided age-band responses rather than an exact numeric age and were therefore excluded from the age-summary statistics. 

Regarding VR familiarity, 25\% reported no prior VR experience, 47.5\% had not used VR in over a year, and 27.5\% had used VR during the past year. Self-reported VR comfort had a median of 3 out of 5 (IQR = 1), with higher values indicating greater comfort with VR technology. Age was recorded as a descriptive demographic characteristic but was not included as a covariate or experimental factor because it was not part of the planned factorial design and the sample was not designed for age-stratified inference.

Participants did not select their delivery medium or ecosystem. Before condition exposure, each participant was assigned by the research team to one of the four Medium $\times$ Ecosystem conditions: VR--Terrestrial, VR--Marine, Video--Terrestrial, or Video--Marine. Assignment was managed during recruitment to maintain balanced cell sizes, with recruitment into each condition ending once 10 participants had completed that condition. This resulted in equal group sizes of $n=10$ across all four conditions.

\subsection{Study Design}
We conducted a $2\times2$ between-subjects study crossing Medium (Embodied Interactive VR vs. Lecture-Style Video) and Ecosystem (Terrestrial vs. Marine), yielding four experimental conditions: VR--Terrestrial, VR--Marine, Video--Terrestrial, and Video--Marine ($n=10$ per condition). \textbf{A fully between-subjects design} was selected because repeated exposure to the two substantially different treatments could have introduced learning, carryover, order, and demand effects. In particular, participants exposed to one condition would already have encountered the species-specific facts, environmental threats, and conservation messages before experiencing the second condition. Assigning each participant to a single condition, therefore, reduced contamination from prior exposure and allowed post-experience responses to be interpreted relative to one treatment.

In the VR conditions, participants completed an immersive, interactive first-person embodiment experience in which they inhabited the perspective of the target animal and encountered pollution and species-specific conservation threats,
including pangolin poaching and blue-shark fishing-net/bycatch. In the Video conditions, participants watched a lecture-style informational video presenting comparable factual and conservation content about the corresponding animal and
ecosystem. The video condition provided a passive, non-interactive educational baseline without first-person embodiment, environmental exploration, or action-contingent interaction.

The study therefore compared the broader embodied interactive VR experience with lecture-style informational video rather than independently manipulating immersion, embodiment, agency, or interaction. Because these features varied
jointly between conditions, observed differences should be attributed to the overall embodied interactive VR treatment rather than to any individual component in isolation. The design further examined whether differences between the two media were consistent across terrestrial and marine contexts.

The terrestrial and marine ecosystems were included deliberately to address RQ2 by testing the same overall educational approach across substantially different ecological contexts. The terrestrial scenario involved a Sunda pangolin navigating a land-based environment and facing pollution and poaching, whereas the marine scenario involved a blue shark navigating an
underwater environment and facing pollution and fishing-net/bycatch. Despite these differences in habitat, locomotion, morphology, and species-specific threat, both scenarios followed a parallel educational structure. This cross-ecosystem design allowed us to examine whether outcome patterns were specific to one species and setting or were consistent across the two tested ecological contexts.

\subsection{Method}
\subsubsection{Procedure}
This study was conducted under institutional ethics approval for the project "Evaluation of an Augmented Reality (AR/VR) Interface and Applications" (DERC Ref. Code: 000979). Participants provided informed consent prior to participation, and no direct personal identifiers were collected. Each session lasted approximately 30--45 minutes and followed a three-phase protocol.

\begin{itemize}
    \item \textbf{Pre-Experience (Phase 1):} Participants completed the pre-experience questionnaire before condition exposure. Demographic and filler items preceded environmentally themed measures to reduce early priming. Participants then completed the ecosystem-specific knowledge quiz and baseline measures of nature connectedness, environmental attitudes, curiosity, and eagerness.
    \item \textbf{Condition Exposure (Phase 2):} Participants underwent their assigned condition. VR participants were
    fitted with a headset and completed the embodied interactive experience, while video participants viewed the corresponding lecture-style informational video on a standard display.
    \item \textbf{Post-Experience (Phase 3):} Participants immediately completed the post-experience questionnaire, including factual knowledge, environmental attitudes, nature connectedness, state empathy, and inquisitiveness. Presence and Body Transfer were additionally administered to participants in the VR conditions.
\end{itemize}

\subsubsection{Measures}
Outcome measures included factual knowledge, environmental attitudes, nature connectedness, state empathy, and inquisitiveness. Perceived environmental awareness was additionally assessed post-experience, while Presence and Body Transfer were measured only within the VR conditions as exploratory experiential measures.

\begin{itemize}
    \item \textbf{Knowledge:} 
    Factual knowledge was assessed using a 10-item ecosystem-specific multiple-choice quiz administered pre- and post-experience, with each correct response contributing one point to a 0--10 score. Items assessed factual information explicitly presented in the corresponding terrestrial or marine condition, including species characteristics, ecology, pollution, and conservation threats. The complete terrestrial and marine instruments are provided in Appendices~\ref{app:knowledge_terrestrial} and~\ref{app:knowledge_marine}.
    
    \item \textbf{Environmental Attitudes and Nature Connectedness:} 
    Nature connectedness was assessed using the Inclusion of Nature in Self (INS) pictorial scale \cite{schultz2002ins}, a single-item measure using overlapping circle diagrams ranging from fully separate to fully overlapping (1--7), administered both pre- and post-experience.
    
    Environmental attitudes were assessed using four repeated 5-point items concerning participants' relationship with and orientation toward the natural environment. The four items were summed to form an Environmental Attitudes composite (range 4--20), with higher scores indicating stronger pro-environmental attitudes. The same items were administered pre- and post-experience, and change scores were calculated as post-experience minus pre-experience.

    \item \textbf{Environmental Awareness:}
    Perceived environmental awareness was assessed post-experience using three 5-point items concerning participants' perceived understanding of the severity and direct effects of the environmental threats presented in the experience. The three items were averaged to form a perceived-awareness composite (range 1--5). Because these items were administered only after condition exposure, they were treated as post-experience awareness measures rather than pre--post change measures.

    \item \textbf{State Empathy:}
    An adapted State Empathy Scale (SES) \cite{shen2010empathy} was administered post-experience using a 0--4 response scale. Items captured affective, cognitive, and associative empathy toward the specific animal encountered in the assigned condition.
    
    \item \textbf{Inquisitiveness:} 
    Inquisitiveness was operationalized using four researcher-adapted state items informed by the Joyous Exploration dimension of the Five-Dimensional Curiosity Scale \cite{kashdan2018curiosity}. The items were contextual adaptations rather than verbatim reproductions of the original trait-scale items. 

    The item ``Right now, I feel curious to learn more about wildlife and ecosystems'' constituted the \emph{Curiosity} measure, while ``Right now, I feel eager to explore environmental topics'' constituted the \emph{Eagerness} measure. Both were administered pre- and post-experience. Their summed score formed the pre/post \emph{Inquisitiveness composite} (range 2--10), and change scores were calculated as post-experience minus pre-experience.

    Two additional items were administered post-experience only: ``I feel a strong urge to find out more about the specific animal I just experienced'' (\emph{animal-specific curiosity}) and ``I want to learn more about how pollution and poaching/bycatch affect different species'' (\emph{threat-learning curiosity}). These two items were averaged to form the post-experience \emph{domain-specific curiosity composite}. All four items used 5-point response scales. The complete inquisitiveness items and scoring procedure are provided in Appendix~\ref{app:inquisitiveness}.
    
    \item \textbf{Presence and Body Transfer:}
    Participants in the VR conditions additionally completed three abbreviated Presence items adapted from the iGroup Presence Questionnaire (IPQ) \cite{schubert2001ipq} and four Body Transfer items adapted from prior virtual body-ownership and non-human embodiment measures. The Body Transfer items drew on Slater et al.'s foundational body-transfer paradigm \cite{slater2010bodytransfer}, subsequent conceptualizations of virtual embodiment \cite{kilteni2012embodiment}, its adaptation to animal embodiment by Ahn et al. \cite{ahn2016experiencing}, and subsequent wildlife-embodiment research \cite{pimentel2022wildlife}. Presence and Body Transfer were included because prior non-human embodiment research has associated these experiential constructs with nature connectedness and conservation-related responses \cite{ahn2016experiencing,pimentel2022wildlife}.
    All administered items used 1--5 response scales. These VR-only measures were used for exploratory correlational analyses examining relationships between subjective immersive experience and affective outcomes; they were not treated
    as comparative outcome measures or as formal mediators of the VR-versus-video effect.
\end{itemize}

%% file: 7_EvaluationResultsV3_final.tex
\section{Evaluation Results}
\label{sec:results}

The results are organized around RQ1, which examines differences between embodied interactive VR and lecture-style informational video, and RQ2, which examines whether these patterns differ between terrestrial and marine contexts. Effect sizes are reported using partial eta squared ($\eta_p^2$) for factorial ANOVAs, Cohen's $d$ for between-group
comparisons, and Cohen's $d_z$ for paired comparisons.

For Likert-derived measures, group-level descriptive statistics are reported as medians and interquartile ranges (Median [IQR]) rather than means and standard deviations. Distribution figures additionally show all individual observations. Complete group-level descriptive statistics and paired pre--post comparisons are provided in Appendix~\ref{app:descriptives}.

\subsection{Multiplicity Control and Test Families}

To control the family-wise error rate across multiple comparisons, the Holm--Bonferroni step-down procedure was applied within each defined family of statistical tests at $\alpha=.05$. Unadjusted $p$-values were retained for transparency, while statistical significance was determined using Holm-adjusted $p$-values ($p_{\mathrm{Holm}}<.05$). For the 13 outcomes in Table~\ref{tab:anova_summary}, three distinct 13-test families were defined by factorial effect: (i) Medium main effects (RQ1), (ii) Medium $\times$ Ecosystem interactions (RQ2), and (iii) Ecosystem main effects (context comparisons). These families were defined by the questions tested rather than by which unadjusted results were significant. Overlapping item-level outcomes and composites were deliberately retained within the same family, making the adjustment conservative. The F-statistics and unadjusted $p$-values remain in Table~\ref{tab:anova_summary}; Table~\ref{tab:holm_anova} reports Holm-adjusted $p$-values. All statements of statistical significance for these omnibus analyses refer to adjusted values unless explicitly described as unadjusted.

For secondary analyses, we adjusted the four within-condition paired comparisons separately for each pre--post outcome (six four-test families), and the 13 exploratory VR-only correlations as one family. The eight aligned-rank transform (ART) sensitivity outcomes were adjusted separately by effect as an eight-test family; because these analyses revisit the same hypotheses with a different estimator, they are used only as sensitivity checks and do not override the primary parametric results. Effect sizes are unchanged by multiplicity adjustment.

\begin{table}[h]
\centering
\caption{\textbf{Two-way ANOVA results for the primary outcome measures.}
Cells report $F/p/\eta_p^2$ with degrees of freedom $(1,36)$.
Environmental-attitude gain uses the revised four-item composite and excludes
INS, which is analyzed separately as nature connectedness.}
\label{tab:anova_summary}
\scriptsize
\setlength{\tabcolsep}{4.2pt}
\begin{tabular}{lccc}
\hline
\textbf{Outcome} &
\textbf{Medium} &
\textbf{Ecosystem} &
\textbf{Medium $\times$ Ecosystem} \\
\hline
Knowledge gain
& $0.25/.622/.007$
& $3.96/.054/.099$
& $0.44/.511/.012$ \\

Environmental-attitude gain
& $3.45/.072/.087$
& $1.10/.301/.030$
& $0.06/.810/.002$ \\

Perceived environmental awareness
& $6.18/.018/.146$
& $0.07/.799/.002$
& $0.36/.552/.010$ \\

INS gain
& $5.25/.028/.127$
& $0.02/.893/.001$
& $0.16/.688/.005$ \\

Affective empathy
& $10.36/.003/.224$
& $1.28/.266/.034$
& $1.70/.200/.045$ \\

Cognitive empathy
& $15.57/<.001/.302$
& $0.87/.357/.024$
& $1.86/.181/.049$ \\

Associative empathy
& $36.04/<.001/.500$
& $1.29/.264/.035$
& $4.00/.053/.100$ \\

Curiosity gain
& $5.88/.020/.140$
& $0.12/.731/.003$
& $0.12/.731/.003$ \\

Eagerness gain
& $3.26/.080/.083$
& $0.81/.373/.022$
& $0.09/.765/.003$ \\

Inquisitiveness-composite gain
& $4.82/.035/.118$
& $0.11/.737/.003$
& $0.11/.737/.003$ \\

Animal-specific curiosity
& $8.33/.007/.188$
& $0.41/.525/.011$
& $0.00/1.000/.000$ \\

Threat-learning curiosity
& $8.53/.006/.192$
& $0.13/.717/.004$
& $2.13/.153/.056$ \\

Domain-specific curiosity
& $10.51/.003/.226$
& $0.04/.850/.001$
& $0.58/.451/.016$ \\
\hline
\end{tabular}
\end{table}

\begin{table}[H]
\centering
\caption{Unadjusted Medium-effect and Holm--Bonferroni-adjusted factorial ANOVA $p$-values for 13 outcomes. Each factorial-effect family contains 13 tests ($\alpha=.05$). Unadjusted Ecosystem and interaction $p$-values and effect sizes appear in Table~\ref{tab:anova_summary}.}
\label{tab:holm_anova}
\scriptsize
\setlength{\tabcolsep}{3pt}
\begin{tabular}{@{}p{0.31\linewidth}ccccp{0.15\linewidth}@{}}
\hline
\textbf{Outcome} &
\shortstack{\textbf{Medium}\\\textbf{raw $p$}} &
\shortstack{\textbf{Medium}\\\textbf{Holm $p$}} &
\shortstack{\textbf{Ecosystem}\\\textbf{Holm $p$}} &
\shortstack{\textbf{Interaction}\\\textbf{Holm $p$}} &
\shortstack{\textbf{Medium}\\\textbf{conclusion}} \\
\hline
Knowledge gain & $.622$ & $.622$ & $.706$ & $1.000$ & Not significant \\
Environmental-attitude gain & $.072$ & $.215$ & $1.000$ & $1.000$ & Not significant \\
Perceived environmental awareness & $.018$ & $.124$ & $1.000$ & $1.000$ & Lost significance \\
INS gain & $.028$ & $.139$ & $1.000$ & $1.000$ & Lost significance \\
Affective empathy & $.003$ & $\mathbf{.028}$ & $1.000$ & $1.000$ & \textbf{Retained} \\
Cognitive empathy & $<.001$ & $\mathbf{.004}$ & $1.000$ & $1.000$ & \textbf{Retained} \\
Associative empathy & $<.001$ & $\mathbf{<.001}$ & $1.000$ & $.689$ & \textbf{Retained} \\
Curiosity gain & $.020$ & $.124$ & $1.000$ & $1.000$ & Lost significance \\
Eagerness gain & $.080$ & $.215$ & $1.000$ & $1.000$ & Not significant \\
Inquisitiveness-composite gain & $.035$ & $.139$ & $1.000$ & $1.000$ & Lost significance \\
Animal-specific curiosity & $.007$ & $.054$ & $1.000$ & $1.000$ & Lost significance \\
Threat-learning curiosity & $.006$ & $.054$ & $1.000$ & $1.000$ & Lost significance \\
Domain-specific curiosity & $.003$ & $\mathbf{.028}$ & $1.000$ & $1.000$ & \textbf{Retained} \\
\hline
\end{tabular}
\par\smallskip
\parbox{\linewidth}{\scriptsize\textit{Note.} Holm--Bonferroni corrections were applied separately to the 13 Medium, 13 Ecosystem, and 13 Medium $\times$ Ecosystem tests. Bold denotes adjusted $p<.05$. ``Lost significance'' denotes an unadjusted Medium effect that did not survive correction. All Ecosystem and interaction effects are nonsignificant after correction. The knowledge-gain Medium value ($.622$) was verified from full-precision analysis.}
\end{table}

\subsection{Statistical Assumption Checks and Robustness}

For each $2\times2$ ANOVA, residual normality was assessed using Shapiro--Wilk tests and Q--Q plots, and homogeneity of variance was assessed using median-centered Levene tests across the four experimental conditions. Potentially influential observations were examined using externally studentized residuals ($|r|>3$) and Cook's distance, using $4/N=.10$ as an inspection threshold. These criteria were treated as diagnostic flags rather than automatic exclusion rules, and no observations were removed solely on the basis of these thresholds.

Residual-normality departures were identified for environmental-attitude gain, INS gain, curiosity gain, eagerness gain, and inquisitiveness-composite gain. Homogeneity of variance was flagged for associative empathy, animal-specific curiosity, and the domain-specific curiosity composite. Influence screening additionally identified several observations with studentized residuals exceeding $|3|$ or Cook's distances above $.10$. Complete diagnostic statistics are provided in Appendix~\ref{app:diagnostics}, and Q--Q plots
are provided in Appendix~\ref{app:qqplots}.

Aligned-rank transform (ART) ANOVAs were conducted as sensitivity analyses for the eight outcomes with a flagged residual-normality or homogeneity-of-variance assumption. The ART analyses preserved the unadjusted parametric significance conclusions for all tested main effects and interactions except the Medium $\times$ Ecosystem interaction for associative empathy. This interaction was marginal in the unadjusted parametric ANOVA ($F(1,36)=4.00$, $p=.053$, $\eta_p^2=.100$) but crossed the conventional threshold under ART ($F(1,36)=4.29$, $p=.046$); neither supports a robust interaction after controlling multiplicity (parametric $p_{\mathrm{Holm}}=.689$ across 13 outcomes; ART $p_{\mathrm{Holm}}=.364$ across eight sensitivity outcomes). Thus, neither analysis provides multiplicity-adjusted evidence of moderation by ecosystem.

ART sensitivity analyses are reported in Appendix~\ref{app:art}.

\subsection{Learning and Environmental Outcomes}

\begin{figure}[H]
    \centering
    \begin{subfigure}[b]{0.24\textwidth}
        \centering
        \includegraphics[page=1,width=\textwidth]{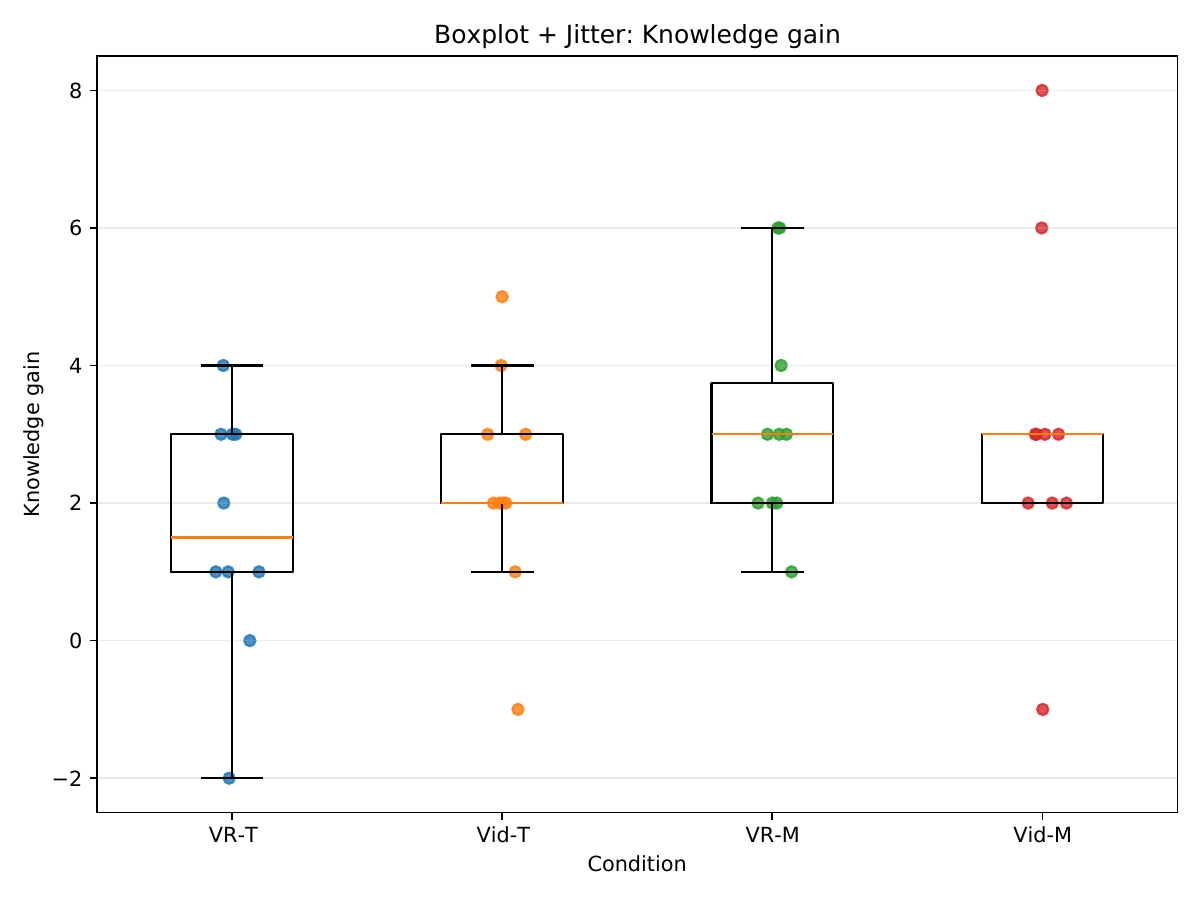}
        \caption{}
        \label{fig:knowledge_gain}
    \end{subfigure}
    \begin{subfigure}[b]{0.24\textwidth}
        \centering
        \includegraphics[page=2,width=\textwidth]{Referenced/EcoShift_Boxplots_Jitter_All_Main_Outcomes_UPDATED.pdf}
        \caption{}
        \label{fig:attitude_gain}
    \end{subfigure}
    \begin{subfigure}[b]{0.24\textwidth}
        \centering
        \includegraphics[page=3,width=\textwidth]{Referenced/EcoShift_Boxplots_Jitter_All_Main_Outcomes_UPDATED.pdf}
        \caption{}
        \label{fig:awareness}
    \end{subfigure}
    \begin{subfigure}[b]{0.24\textwidth}
        \centering
        \includegraphics[page=4,width=\textwidth]{Referenced/EcoShift_Boxplots_Jitter_All_Main_Outcomes_UPDATED.pdf}
        \caption{}
        \label{fig:ins_gain}
    \end{subfigure}
    
    \caption{\textbf{Distributions of learning and environmental outcomes.}
    Boxes show the interquartile range with the median; whiskers extend to observations within $1.5\times$IQR, and jittered points show individual participants ($n=10$ per condition). Where quartiles or whisker endpoints coincide, box or whisker lines may visually collapse. Panels show (a) knowledge gain, (b) environmental-attitude gain,
    (c) post-experience perceived environmental awareness, and (d) INS gain.}

    \Description{Four box-and-jitter plots compare knowledge gain, environmental-attitude gain, post-experience perceived environmental awareness, and INS nature-connectedness gain across the four experimental conditions. Knowledge gains occur across both media, while the VR conditions generally show higher distributions for perceived awareness and INS gain. Individual participant observations are displayed.}
    
    \label{fig:app_knowledge_boxwhiskers}
\end{figure}

Figure~\ref{fig:app_knowledge_boxwhiskers} presents the individual data distributions for knowledge gain, environmental-attitude gain, perceived environmental awareness, and INS gain. Boxes show the interquartile range and median, while jittered points show all participants in each condition.

\subsubsection{Knowledge}

All four conditions showed significant pre--post improvements in factual knowledge, even after Holm correction across the four paired tests (all adjusted $p\leq.019$; Appendix~\ref{app:descriptives}). However, knowledge gain did not differ significantly by Medium, $F(1,36)=0.25$, $p=.622$, $\eta_p^2=.007$ (Table~\ref{tab:anova_summary}). There was also no significant Medium $\times$ Ecosystem interaction, $F(1,36)=0.44$, $p=.511$, $\eta_p^2=.012$. 

The Ecosystem main effect approached, but did not reach, statistical significance, $F(1,36)=3.96$, $p=.054$, $\eta_p^2=.099$. Marine groups began with lower knowledge scores than the corresponding terrestrial groups, providing greater room for improvement; the gain-score difference should therefore be interpreted cautiously rather than as evidence of an ecosystem-specific learning advantage. Overall, there was no significant Medium difference in factual knowledge gain. Knowledge quiz scores are objective summed scores and are therefore reported using conventional mean-based summaries in  Appendix~\ref{app:descriptives}, Table~\ref{tab:app_knowledge}. Median [IQR] summaries for the ordinal and
Likert-derived pre--post measures, together with paired-comparison statistics, are reported in Appendix~\ref{app:descriptives}, Table~\ref{tab:app_prepost_likert}.

\subsubsection{Environmental Attitudes and Awareness}

The revised Environmental Attitudes composite uses only the four repeated 1--5 environmental-attitude items; INS is excluded from this composite and analyzed separately as nature connectedness. Environmental-attitude scores increased significantly within both VR conditions even after Holm correction across the four paired tests  (VR--Terrestrial: $p_{\mathrm{Holm}}=.030$, $d_z=1.03$; VR--Marine: $p_{\mathrm{Holm}}=.027$, $d_z=1.11$), whereas the corresponding changes did not reach significance in either video condition (Video--Terrestrial: $p_{\mathrm{Holm}}=.239$, $d_z=.40$;
Video--Marine: $p_{\mathrm{Holm}}=.155$, $d_z=.63$).

Critically, however, the between-condition factorial analysis did not show a statistically significant Medium effect on attitude gain, $F(1,36)=3.45$, $p=.072$, $\eta_p^2=.087$ (Table~\ref{tab:anova_summary}). The direction of the difference favored VR, but this result should be treated as inconclusive rather than as evidence of a reliable medium difference. Neither the Ecosystem main effect ($p=.301$) nor the Medium $\times$ Ecosystem interaction ($p=.810$) was significant.

Perceived environmental awareness was assessed post-experience only. The factorial analysis showed an unadjusted significant Medium effect, $F(1,36)=6.18$, $p=.018$, $\eta_p^2=.146$ (Table~\ref{tab:anova_summary}), which did not remain significant after Holm correction ($p_{\mathrm{Holm}}=.124$; Table~\ref{tab:holm_anova}). Post-experience awareness scores were descriptively higher under VR treatment, but the family-wise analysis does not establish a reliable Medium difference. Neither Ecosystem ($p=.799$) nor the interaction ($p=.552$) was significant. Because this measure was administered only after exposure, this finding represents a post-experience difference rather than a pre--post change in awareness.

\subsubsection{Nature Connectedness}

A two-way ANOVA on INS gain scores showed an unadjusted main effect of Medium, $F(1,36)=5.25$, $p=.028$, $\eta_p^2=.127$ (Table~\ref{tab:anova_summary}), which did not remain significant after Holm correction ($p_{\mathrm{Holm}}=.139$) (Table~\ref{tab:holm_anova}).

Among the four within-condition paired comparisons, only VR--Marine retained a significant increase in nature connectedness after correction ($p_{\mathrm{Holm}}=.0053$). The corresponding increase in VR--Terrestrial did not survive correction ($p_{\mathrm{Holm}}=.0659$), while neither video condition showed a significant pre--post change (both $p_{\mathrm{Holm}}=.104$)
(Appendix~\ref{app:descriptives}, Tables~\ref{tab:app_prepost_likert} and ~\ref{tab:holm_paired}). Neither the Ecosystem main effect ($p=.893$) nor the Medium $\times$ Ecosystem interaction ($p=.688$) was significant in the unadjusted parametric analysis. The ART sensitivity analysis similarly indicated an unadjusted Medium effect ($p=.018$), which did not survive Holm correction across the eight ART Medium-effect tests ($p_{\mathrm{Holm}}=.073$). 

Thus, although VR--Marine demonstrated a significant within-condition improvement, neither the primary ANOVA nor the ART sensitivity analysis provided multiplicity-adjusted evidence of an overall Medium effect on INS gain. Furthermore, the nonsignificant interaction does not establish that the treatment effects were equivalent across ecosystems.

\subsection{State Empathy}
\begin{figure}[H]
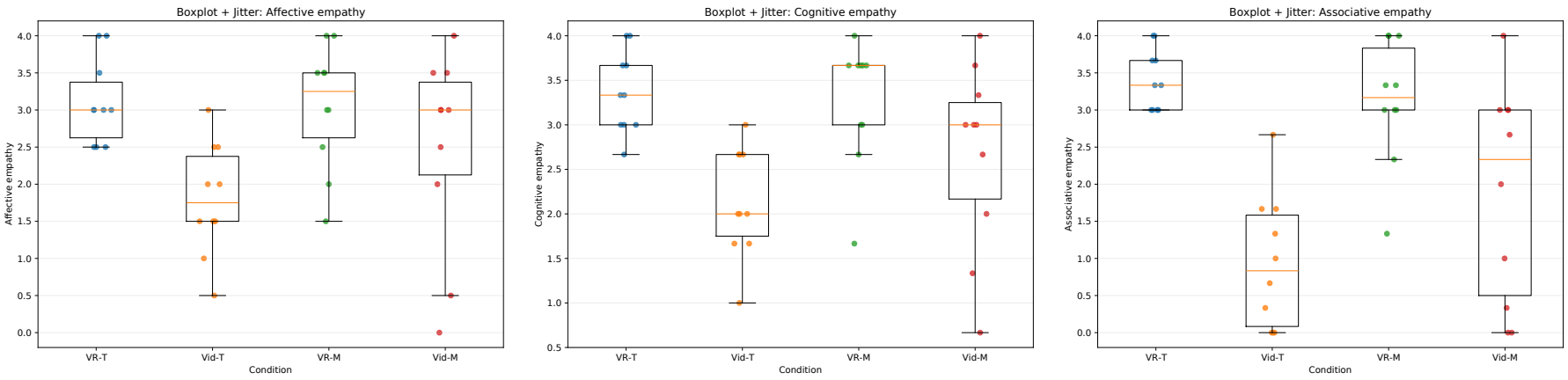

    \centering
    \begin{subfigure}[b]{0.28\textwidth}
        \centering
        \includegraphics[page=5,width=\textwidth]{Referenced/EcoShift_Boxplots_Jitter_All_Main_Outcomes_UPDATED.pdf}
        \caption{}
        \label{fig:affective_empathy}
    \end{subfigure}
    \begin{subfigure}[b]{0.28\textwidth}
        \centering
        \includegraphics[page=6,width=\textwidth]{Referenced/EcoShift_Boxplots_Jitter_All_Main_Outcomes_UPDATED.pdf}
        \caption{}
        \label{fig:cognitive_empathy}
    \end{subfigure}
    \begin{subfigure}[b]{0.28\textwidth}
        \centering
        \includegraphics[page=7,width=\textwidth]{Referenced/EcoShift_Boxplots_Jitter_All_Main_Outcomes_UPDATED.pdf}
        \caption{}
        \label{fig:associative_empathy}
    \end{subfigure}
    
    \caption{\textbf{Distributions of State Empathy subscales (SES).}
    Boxes indicate the interquartile range with the median, whiskers follow the $1.5\times$IQR rule, and jittered points show all individual observations. Panels show (a) affective, (b) cognitive, and (c) associative empathy.}

    \Description{Three box-and-jitter plots compare affective, cognitive, and associative empathy across VR-Terrestrial, Video-Terrestrial, VR-Marine, and Video-Marine conditions. Individual observations are shown. Empathy scores are generally higher in the VR conditions, with the largest separation between media visible for associative empathy.}

    \label{fig:app_empathy_boxwhiskers}
\end{figure}

Figure~\ref{fig:app_empathy_boxwhiskers} shows the distributions of affective, cognitive, and associative empathy. Exact Median [IQR] values for each group are provided in Appendix~\ref{app:descriptives}.

After the 13-test Holm adjustment, VR treatment retained significant advantages on all three State Empathy subscales. The Medium effects were affective empathy ($F(1,36)=10.36$, unadjusted $p=.003$, $p_{\mathrm{Holm}}=.028$, $\eta_p^2=.224$), cognitive empathy ($F(1,36)=15.57$, unadjusted $p<.001$, $p_{\mathrm{Holm}}=.004$, $\eta_p^2=.302$), and associative empathy ($F(1,36)=36.04$, unadjusted $p<.001$, $p_{\mathrm{Holm}}<.001$, $\eta_p^2=.500$). Associative empathy showed the largest Medium effect among the primary outcomes, indicating the strongest separation between the two media on participants' reported identification and kinship with the animal.

\begin{table}[h]
\centering
\caption{Two-way ANOVA: Empathy Subscales - F(1,36), P-value}
\label{tab:empathy-anova}
\small
\setlength{\tabcolsep}{1.8pt}
\begin{tabular}{lcccc}
\hline
Subscale & \textbf{Medium} & \textbf{Ecosystem} & \textbf{Medium $\times$ Ecosystem} \\
\hline
Affective   & $F = 10.36, p = .003$ & $F = 1.28, p = .266$ & $F = 1.70, p = .200$ \\
Cognitive   & $F = 15.57, p < .001$ & $F = 0.87, p = .357$ & $F = 1.86, p = .181$ \\
Associative & $F = 36.04, p < .001$ & $F = 1.29, p = .264$ & $F = 4.00, p = .053$ \\
\hline
\multicolumn{4}{l}{\scriptsize Note: All $F$-statistics are reported with degrees of freedom (1, 36)}
\end{tabular}
\end{table}

No significant Ecosystem main effects were observed for affective ($p=.266$), cognitive ($p=.357$), or associative empathy ($p=.264$). The parametric Medium $\times$ Ecosystem interaction for associative empathy was close to the conventional $p<.05$ threshold, $F(1,36)=4.00$, $p=.053$, $\eta_p^2=.100$. As noted above, the corresponding ART analysis yielded $p=.046$. However, as the conclusion changes across analytic approaches, we do not treat this interaction as robust evidence that the treatment effect differed by ecosystem.

Descriptively, Video--Marine responses tended to be higher than Video--Terrestrial responses across the three empathy subscales, whereas empathy scores were comparatively high in both VR conditions. Because none of the Ecosystem main effects reached significance, this pattern is treated as descriptive rather than as evidence that the marine context was intrinsically more empathic. Possible explanations for this difference in passive viewing, including the visual immediacy of fishing-net/bycatch compared with the narrative and intentional aspects of poaching, are considered in Section~\ref{sec:discussion}.

Overall, empathy results showed the clearest separation between the two media. Unlike knowledge outcomes, for which no significant Medium difference in gain was observed, empathy outcomes consistently favored embodied interactive VR.
This pattern suggests that the broader embodied interactive VR treatment may be particularly useful for supporting emotional connection, perspective-taking, and identification with non-human animals.

\subsection{Inquisitiveness}
\begin{figure}[H]
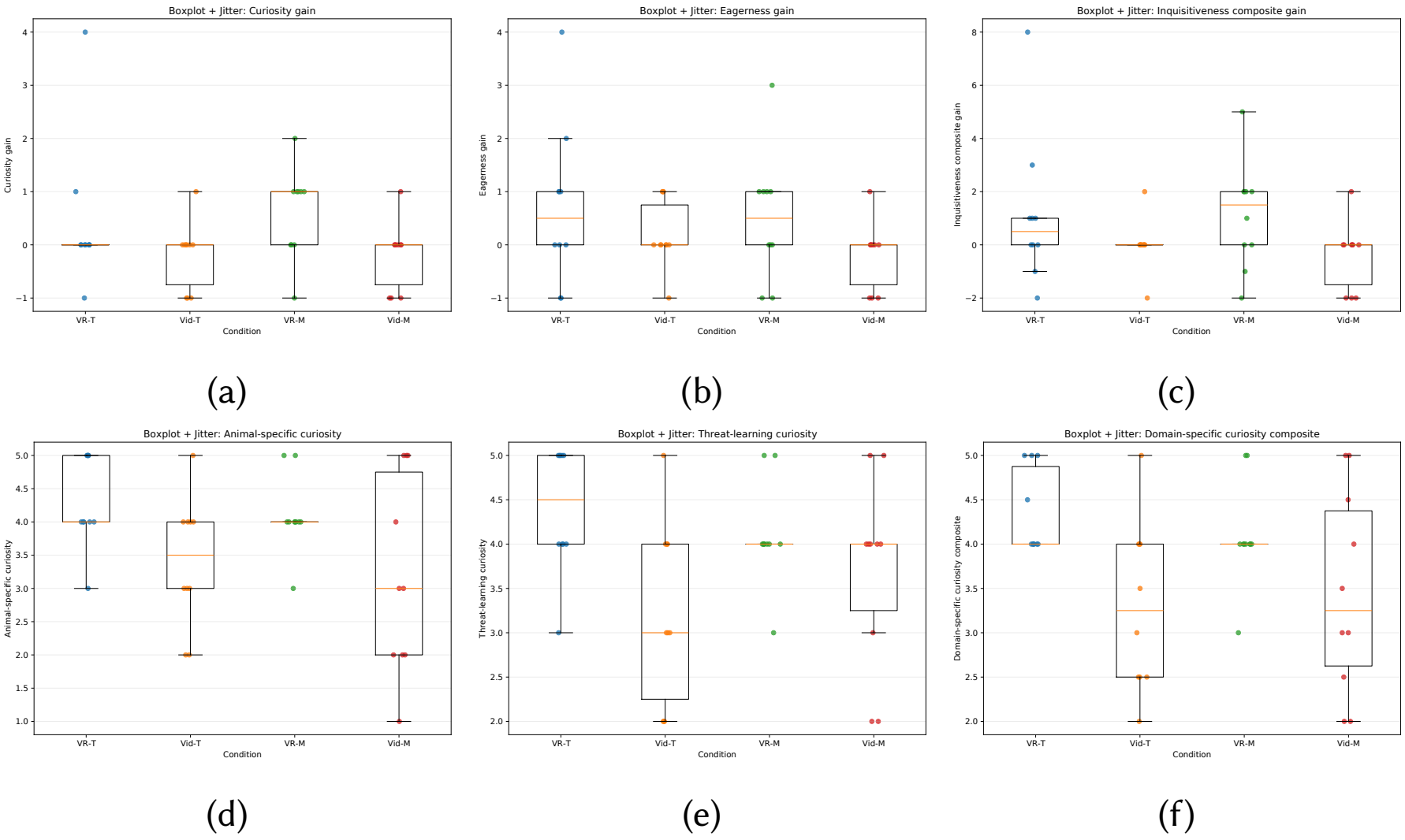

    \centering
    \begin{subfigure}[b]{0.28\textwidth}
        \centering
        \includegraphics[page=8,width=\textwidth]{Referenced/EcoShift_Boxplots_Jitter_All_Main_Outcomes_UPDATED.pdf}
        \caption{}
        \label{fig:curiosity_gain}
    \end{subfigure}
    \begin{subfigure}[b]{0.28\textwidth}
        \centering
        \includegraphics[page=9,width=\textwidth]{Referenced/EcoShift_Boxplots_Jitter_All_Main_Outcomes_UPDATED.pdf}
        \caption{}
        \label{fig:eagerness_gain}
    \end{subfigure}
    \begin{subfigure}[b]{0.28\textwidth}
        \centering
        \includegraphics[page=10,width=\textwidth]{Referenced/EcoShift_Boxplots_Jitter_All_Main_Outcomes_UPDATED.pdf}
        \caption{}
        \label{fig:inquisitiveness_composite_gain}
    \end{subfigure}
    \begin{subfigure}[b]{0.28\textwidth}
        \centering
        \includegraphics[page=11,width=\textwidth]{Referenced/EcoShift_Boxplots_Jitter_All_Main_Outcomes_UPDATED.pdf}
        \caption{}
        \label{fig:animal_specific_curiosity}
    \end{subfigure}
    \begin{subfigure}[b]{0.28\textwidth}
        \centering
        \includegraphics[page=12,width=\textwidth]{Referenced/EcoShift_Boxplots_Jitter_All_Main_Outcomes_UPDATED.pdf}
        \caption{}
        \label{fig:threat_learning_curiosity}
    \end{subfigure}
    \begin{subfigure}[b]{0.28\textwidth}
        \centering
        \includegraphics[page=13,width=\textwidth]{Referenced/EcoShift_Boxplots_Jitter_All_Main_Outcomes_UPDATED.pdf}
        \caption{}
        \label{fig:domain_specific_curiosity_composite}
    \end{subfigure}
    
    \caption{\textbf{Distributions of inquisitiveness outcomes.} Boxes indicate the interquartile range with the median, whiskers follow the $1.5\times$IQR rule, and jittered points show all individual observations. Panels show (a) curiosity gain, (b) eagerness gain, (c) inquisitiveness-composite gain, (d) animal-specific curiosity, (e) threat-learning curiosity, and (f) domain-specific curiosity.}

    \Description{Six box-and-jitter plots compare VR-Terrestrial, Video-Terrestrial, VR-Marine, and Video-Marine participants. Panels show curiosity gain, eagerness gain, inquisitiveness-composite gain, animal-specific curiosity, threat-learning curiosity, and domain-specific curiosity. Individual participant observations are overlaid on each boxplot. Across most curiosity measures, the VR conditions tend to have higher distributions than the corresponding video conditions.}
    
    \label{fig:app_inquisitive_boxwhiskers}
\end{figure}

Figure~\ref{fig:app_inquisitive_boxwhiskers} combines the principal inquisitiveness outcomes: curiosity gain, eagerness gain, the pre--post inquisitiveness composite, animal-specific curiosity, threat-learning curiosity, and the post-experience domain-specific curiosity composite.

Curiosity gain had an unadjusted Medium effect ($F(1,36)=5.88$, $p=.020$, $\eta_p^2=.140$), but not after Holm correction ($p_{\mathrm{Holm}}=.124$). Eagerness gain was not significant ($F(1,36)=3.26$, $p=.080$, $p_{\mathrm{Holm}}=.215$, $\eta_p^2=.083$). The inquisitiveness-gain composite, combining curiosity and eagerness, was significant before correction but not after Holm adjustment ($F(1,36)=4.82$, $p=.035$, $p_{\mathrm{Holm}}=.139$, $\eta_p^2=.118$). 

Post-experience animal-specific curiosity ($F(1,36)=8.33$, unadjusted $p=.007$, $p_{\mathrm{Holm}}=.054$, $\eta_p^2=.188$) and threat-learning curiosity ($F(1,36)=8.53$, unadjusted $p=.006$, $p_{\mathrm{Holm}}=.054$, $\eta_p^2=.192$) did not individually survive Holm adjustment. Their averaged domain-specific curiosity composite remained significant after Holm–Bonferroni correction ($F(1,36)=10.51$, unadjusted $p=.003$, $p_{\mathrm{Holm}}=.028$, $\eta_p^2=.226$), indicating stronger domain-specific curiosity in the VR condition.

Neither Ecosystem main effects nor Medium $\times$ Ecosystem interactions were significant for any of these outcomes (all unadjusted $p>.05$; Table~\ref{tab:anova_summary}). These results remained the same after family-wise Holm adjustment for these outcomes (Table~\ref{tab:holm_anova}). Exploratory ART sensitivity analyses identified Holm-adjusted Medium effects for curiosity gain and animal-specific curiosity, although neither remained significant in the primary parametric ANOVAs after correction ($p_{\mathrm{Holm}}>.05$) (Table~\ref{tab:holm_art}). These differences
are interpreted as method-dependent findings rather than confirmatory evidence,
particularly because the analytical methods and correction-family sizes differ.

Detailed item-level medians, paired comparisons, and supplementary between-group effect sizes are reported in Appendix~\ref{app:descriptives}.

\subsection{Cross-Ecosystem Pattern}

Across the primary outcomes, no Ecosystem main effect reached the conventional $p<.05$ threshold. The closest was knowledge gain ($p=.054$), for which marine participants also began from lower baseline knowledge. Similarly, no Medium $\times$ Ecosystem interaction provided robust evidence of moderation. The associative-empathy interaction had unadjusted $p=.053$ under ANOVA and p=$.046$ under ART, but neither remained significant after multiplicity correction.

Taken together, the analyses did not identify statistically significant Ecosystem main effects or Medium × Ecosystem interactions after Holm correction across the terrestrial and marine contexts examined. These findings suggest that the common embodied interaction structure can be examined across distinct ecological settings, although the present study does not establish equivalent treatment effects or generalizability beyond the two contexts tested.

\subsubsection{Effect-Size Pattern}

The effect-size pattern further distinguishes factual-learning outcomes from affective and motivational outcomes. The Medium effect on knowledge gain was negligible ($\eta_p^2=.007$), with no significant Medium difference in factual
knowledge gain. Environmental-attitude gain showed a larger but non-significant directional Medium effect ($\eta_p^2=.087$), while perceived awareness ($\eta_p^2=.146$, $p_{\mathrm{Holm}}=.124$) and nature connectedness (INS gain; $\eta_p^2=.127$, $p_{\mathrm{Holm}}=.139$) showed significant Medium effects but did not survive family-wise correction.

The largest Medium effects occurred for empathy, particularly associative empathy ($\eta_p^2=.500$), followed by cognitive ($\eta_p^2=.302$) and affective empathy ($\eta_p^2=.224$). 

Among the curiosity-related outcomes with significant medium effects, only the domain-specific curiosity composite remained significant after correction ($\eta_p^2=.226$, $p_{\mathrm{Holm}}=.028$); curiosity gain ($\eta_p^2=.140$, $p_{\mathrm{Holm}}=.124$) and the inquisitiveness composite ($\eta_p^2=.118$, $p_{\mathrm{Holm}}=.139$) did not. 

Thus, the clearest differences between the two media occurred in affective and motivational outcomes rather than factual knowledge acquisition. The especially large effect for associative empathy indicates that reported identification and perceived kinship with the animal showed the strongest differentiation between media, alongside a multiplicity-adjusted difference in domain-specific curiosity, while the nature-connectedness and awareness patterns remain descriptive. Overall, the findings indicate that the embodied interactive VR treatment was associated with stronger outcomes across several affective and motivational dimensions, while both media supported substantial factual knowledge gains.

\subsection{VR-Only Analysis: Presence and Body Transfer}

Presence and Body Transfer were analyzed only among participants in the VR conditions ($N=20$) and are therefore treated as exploratory experiential measures rather than comparative outcomes.

\begin{table}[h]
\centering
\caption{VR-Only Presence and Body Transfer, Median [IQR]}
\label{tab:presence_bodytransfer}
\small
\setlength{\tabcolsep}{3.5pt}
\begin{tabular}{lccccc}
\hline
\textbf{Measure} &
\textbf{Overall VR} &
\textbf{VR-T} &
\textbf{VR-M} &
\textbf{$p$} &
\textbf{$d$} \\
\hline
Presence &
4.17 [4.00, 4.75] &
4.17 [4.00, 4.58] &
4.17 [4.00, 4.92] &
.777 & .13 \\

Body Transfer &
4.00 [3.25, 4.25] &
3.75 [3.31, 4.25] &
4.00 [3.44, 4.19] &
.883 & .07 \\
\hline
\multicolumn{6}{l}{\scriptsize
Note:  T = Terrestrial, M = Marine. $p$ and $d$ compare the terrestrial and marine VR conditions.}
\end{tabular}
\end{table}

Presence (VR-Terrestrial: $Median = 4.17$; VR-Marine: $Median = 4.17$; with $p = .777$, $d = 0.13$) and Body Transfer (VR-Terrestrial: $Median = 3.75$; VR-Marine: $Median = 4.00$; $p = .883$, $d = 0.07$) did not differ significantly between the two VR ecosystems (Table~\ref{tab:presence_bodytransfer}). The two experiential measures were strongly positively correlated ($r=.825$, $r^2=.680$), and this association remained significant after Holm--Bonferroni correction across the 13 exploratory VR-only correlations ($p_{\mathrm{Holm}}<.001$). This indicates that participants who felt more present in the virtual environment also reported stronger embodied role-taking (Appendix~\ref{app:vr_correlations}, Table~\ref{tab:app_presence_body_transfer_corr}).

Exploratory Pearson correlations further revealed positive associations between these experiential qualities and key affective outcomes (Appendix~\ref{app:vr_correlations},
Table~\ref{tab:correlation_outcomes}). These correlations were further adjusted as one 13-test family, including the Presence--Body Transfer association. After Holm--Bonferroni adjustment across the 13-test VR-only correlation family, Presence remained significantly associated with affective empathy ($r=.657$, $p_{\mathrm{Holm}}=.0115$, $r^2=.432$), cognitive empathy ($r=.719$, $p_{\mathrm{Holm}}=.0039$, $r^2=.517$), and the overall empathy composite ($r=.682$, $p_{\mathrm{Holm}}=.0074$, $r^2=.465$).

Body Transfer exhibited a similar pattern, retaining significant positive correlations with
affective empathy ($r=.746$, $p_{\mathrm{Holm}}=.0019$), cognitive empathy ($r=.706$, $p_{\mathrm{Holm}}=.0045$), associative empathy ($r=.575$, $p_{\mathrm{Holm}}=.0479$), and the overall empathy composite ($r=.710$, $p_{\mathrm{Holm}}=.0045$, $r^2=.505$). In contrast, associations with nature connectedness (INS gain) did not survive Holm correction, while associations with curiosity gain were nonsignificant even before adjustment. The Presence--associative empathy association also did not retain significance after correction.

Taken together, these exploratory findings suggest that greater subjective presence and embodied
role-taking within interactive VR were associated with higher self-reported empathy. Although similar positive associations were observed for nature connectedness, they were not statistically significant after correction. These results highlight the potential relevance of experiential engagement to affective outcomes without establishing causal or mediating relationships.

\subsection{Qualitative Observations}

Informal researcher observations provided illustrative context for the quantitative findings. Behaviors were included when they recurred across multiple study sessions and were directly related to the interaction being experienced, such as responses to pollution feedback or species-specific conservation threats. No predetermined frequency threshold or independent
confirmation by multiple researchers was required. Unsolicited participant comments were included only when they directly illustrated participants' interpretation of, or engagement with, the embodied animal perspective.

During the foraging phases, recurring behaviors included avoiding polluted objects after participants encountered the associated score penalty and contamination feedback. During the threat phases, participants also responded through species-specific movement. In the terrestrial scenario, participants searched for shelter or moved toward burrows after detecting the poacher, whereas in the marine scenario participants changed direction or depth while attempting to evade fishing nets, suggesting that environmental consequences were interpreted as part of the interaction rather than as abstract information.

Two unsolicited post-experience comments were retained as illustrative examples of how participants interpreted the embodied animal role. One participant remarked, ``I wanted to eat the shark swimming around,'' referring to a larger shark in the marine environment even though predation on that animal was not an implemented interaction. Another commented, ``It may be good to have blood after eating the fishes for increased realism,'' expressing an expectation for sensory feedback consistent with the embodied predator role.

Because these observations were not systematically coded and no frequency counts or inter-rater agreement measures were collected, they are presented as contextual examples rather than as independent qualitative evidence. They illustrate behaviors and comments consistent with the quantitative findings on empathy, nature connectedness, and curiosity.

%% file: 8_DiscussionV2_final.tex
\section{Discussion}
\label{sec:discussion}

\subsection{Theoretical Mechanisms of Embodied Learning}

After Holm correction of the 13 primary Medium comparisons, embodied interactive VR showed reliable advantages in all three state-empathy subscales and the domain-specific curiosity composite. Differences for nature connectedness, perceived awareness, general curiosity, and inquisitiveness remained directionally favorable to VR but did not survive correction, while environmental-attitude gains were inconclusive. In contrast, both media supported substantial improvements in factual knowledge, with no significant Medium difference. These findings suggest that embodied interactive VR's primary educational contribution lies not in improving information acquisition, but in strengthening learners' emotional and motivational engagement with environmental issues. This interpretation aligns with theories of embodied cognition and perspective-taking, which propose that learning is influenced not only by the information presented but also by how learners experience that information. By allowing participants to perceive environmental threats through the perspective of a non-human animal, EcoShift VR presented conservation issues through first-person interaction rather than observation alone. Rather than simply learning about pollution or poaching, participants directly encountered their consequences through interaction, which may help explain the strong empathy findings and the descriptive nature-connectedness trend.

Although Ecosystem did not produce a significant main effect on any empathy subscale, a descriptive difference emerged within the video conditions, where Video--Marine participants reported higher empathy than Video--Terrestrial participants. This pattern should not be interpreted as indicating that the marine threat was inherently more visceral: being pursued by a poacher in the terrestrial scenario also represents an immediate and potentially salient threat. One possible explanation is that fishing-net entanglement may have been more visually immediate and readily interpretable in the passive video format, whereas the significance of poaching may depend more strongly on understanding human intent and the broader narrative context. Unmeasured factors such as prior familiarity with the species, species-specific attitudes, or differences in the visual presentation of the threats may also have contributed. In the VR conditions, empathy remained comparatively high across both ecosystems, suggesting that first-person interaction may have reduced reliance on such presentation-specific cues. Given the non-significant Ecosystem effects and the method-sensitive Medium $\times$ Ecosystem interaction for associative empathy, these cross-ecosystem differences should be interpreted cautiously.

This interpretation is also consistent with the exploratory VR-only analysis. Participants reported high levels of Presence and Body Transfer, which were themselves strongly associated ($r=.825$, $p<.001$). Higher Presence was associated with stronger affective and cognitive empathy, while Body Transfer was additionally associated with associative empathy; both measures were positively associated with the overall empathy composite after Holm correction. Although VR–Marine demonstrated a significant within-condition increase in nature connectedness, neither the overall Medium effect nor the correlations between nature-connectedness gain and these experiential measures remained statistically significant after correction. The significant within-condition increase in nature connectedness observed for VR--Marine raises the possibility that ecosystem-specific experiential features may influence participants' responses. Differences in environmental presentation, navigation, sensory feedback, or perceived immersion could contribute to variation in nature connectedness. However, the Medium $\times$ Ecosystem interaction was not statistically significant, and these experiential features were not independently manipulated. Consequently, the observed VR--Marine improvement should not be interpreted as evidence that marine embodiment or higher environmental quality produces stronger nature connectedness. Future studies could systematically manipulate environmental fidelity and immersion while measuring their relationships with changes in nature connectedness. 

\begin{figure}[H]
    \centering
    \includegraphics[width=0.70\textwidth, height=0.22\textheight]{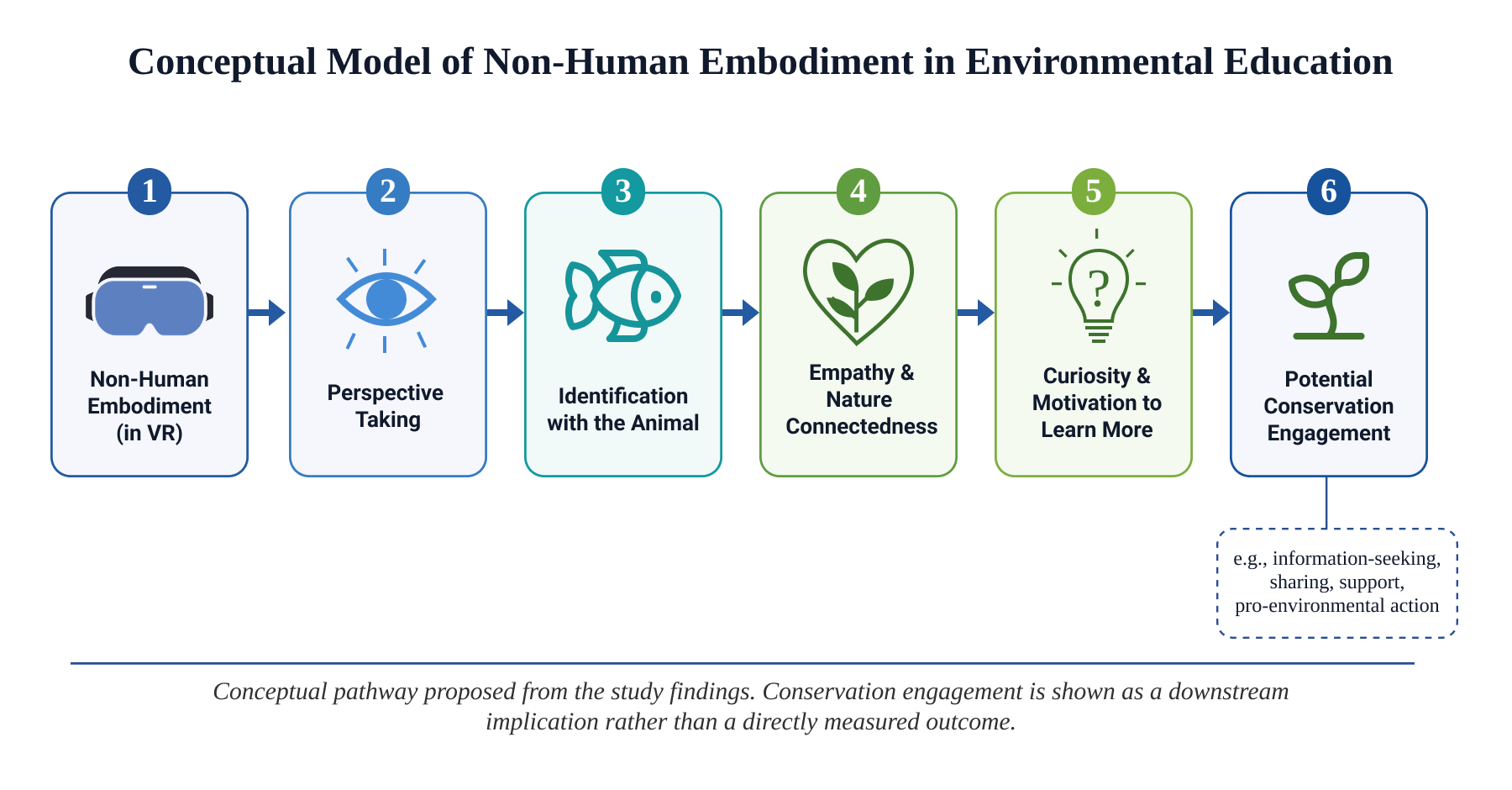}
    \captionsetup{font=scriptsize}
    \caption{Conceptual model of how non-human embodiment in VR may influence environmental education outcomes.}
    \Description{A sequential conceptual model linking embodied interaction to first-person perspective taking, identification with a non-human animal, affective connection, epistemic motivation, and potential conservation engagement. The pathway is presented as a proposed interpretation rather than a tested causal sequence.}
    \label{fig:conceptual_model}
\end{figure}

Presence and Body Transfer showed significant positive associations with overall empathy, corresponding to approximately 46–50\% shared variance after Holm correction. Their associations with nature-connectedness gain accounted descriptively for approximately 26–31\% shared variance but did not survive family-wise adjustment. These exploratory patterns suggest that the subjective experience of "being there" and identifying with the virtual animal is closely linked to the affective benefits of embodied interactive VR. This pattern is consistent with the conceptual pathway proposed in Figure~\ref{fig:conceptual_model}, in which embodied perspective-taking may support identification with the virtual animal, strengthen affective connection, and potentially contribute to broader nature connectedness and downstream conservation engagement. However, this remains exploratory rather than evidence that Presence or Body Transfer mediated the VR-versus-video differences.

These findings align with embodied cognition and VR perspective-taking research, which argues that actively experiencing another entity's sensorimotor perspective can support empathy beyond passive observation. Recent HCI systems such as Wolfborn \cite{zhou2026wolfborn} similarly show how coherent non-human interaction can support emotional engagement and empathy. Our exploratory analysis is consistent with this interpretation: participants reporting stronger Presence and Body Transfer also reported greater empathy, while the nature-connectedness correlations did not survive Holm adjustment. However, because these measures were collected only within the VR conditions, they should be interpreted as experiential associations rather than evidence of a causal mechanism. Our results further extend this line of work by showing broadly consistent patterns across the two ecological contexts tested while comparing embodied interactive VR with instructional video presenting comparable factual and conservation content. Both media produced substantial improvements in quiz performance, with no significant Medium difference in knowledge gain. Instead, the clearest differences between the two treatments occurred in affective and motivational outcomes, where embodied interactive VR appears to contribute primarily by enriching the affective dimensions of learning--helping learners feel connected to environmental issues rather than simply understanding them. These findings position embodied interactive VR as a complement to conventional instructional media, particularly when educational objectives extend beyond factual recall toward fostering empathy, connectedness, and motivation for conservation.

\subsection{Implications for Future Conservation Behavior}

While this study measured immediate post-experience responses, the affective and motivational outcomes observed in VR represent factors that prior work associates with pro-environmental behavior. Environmental knowledge and awareness alone do not reliably translate into pro-environmental behavior; behavioral change also depends on factors such as attitudes, norms, perceived control, responsibility, and situational constraints \cite{kollmuss2002mind,bamberg2007meta}. The stronger identity-level kinship and domain-specific curiosity observed under interactive, embodied VR may increase the personal relevance of conservation issues and support later long-term engagement, such as information seeking, donating, or supporting wildlife-protection initiatives.

However, these implications should be interpreted cautiously because the present study measured only immediate post-experience responses. While the findings suggest that VR can strengthen the emotional and motivational foundations of conservation behavior, they do not demonstrate that participants actually changed their behavior after the study. Future work should therefore include behavioral outcome measures, such as donation choices, petition sign-ups, voluntary information-seeking, or delayed follow-up surveys, to examine whether the affective gains produced by VR translate into sustained conservation engagement.

\subsection{Conceptual Model of Non-Human Embodiment in Environmental Education}

To explain why embodied interactive VR showed stronger affective and motivational outcomes while factual knowledge gains were similar across media, we propose a conceptual framework describing one possible pathway from embodied interaction to environmental engagement:

\begin{itemize}
    \item \textbf{From Embodiment to Perspective Taking:} By transitioning the participant from an external observer to an active agent within a vulnerable non-human body, the system is designed to support first-person perspective taking. This cognitive shift is consistent with the large main effect of medium observed on our cognitive empathy subscale ($\eta_p^2 = .302$), which explicitly captured perspective-taking items such as seeing the world through the animal's eyes.
    
    \item \textbf{From Perspective Taking to Identification:} Inhabiting the animal's point-of-view and experiencing its physical constraints may support psychological identification. This node represents the strongest connection in our framework. This relationship is consistent with the large Medium effect observed for associative empathy ($\eta_p^2=.500$). The strong separation between media on associative empathy suggests that the broader embodied interactive VR experience may reduce psychological distance between human users and non-human subjects.
    
    \item \textbf{From Identification to Affective Connection:} As users identify more closely with the animal, threats to that animal may become more personally salient rather than remaining abstract environmental information. This interpretation is consistent with the Medium effects on affective empathy ($\eta_p^2 = .224$) while the nature connectedness difference ($\eta_p^2 = .127$) remains a descriptive pattern that did not survive multiplicity correction. This pattern suggests that identifying with the animal may heighten the emotional salience of its vulnerability, even though a corresponding increase in broader nature connectedness was not statistically established after correction.
    
    \item \textbf{From Affective Connection to Epistemic Motivation:} Greater emotional engagement may, in turn, support motivation to learn, understand, and explore. This interpretation is consistent with the Medium effect on the domain-specific curiosity composite ($\eta_p^2 = .226$), suggesting that affective engagement and informational interest may be closely related within the embodied interactive experience, where the deep emotional engagement may prompt a proactive desire to learn more.
    
    \item \textbf{From Motivation to Conservation Engagement:} Ultimately, our model positions these heightened affective and epistemic states as factors that may support subsequent conservation engagement. While factual knowledge alone is rarely a sufficient driver for lifestyle adjustments or civic engagement, individuals who experience an identity-level kinship, acute emotional relevance, and active curiosity are more inclined toward subsequent long-term conservation engagement \cite{kollmuss2002mind,bamberg2007meta}. However, the present study did not measure behavioral change. Future work is therefore needed to determine whether stronger connection and curiosity translate into longer-term information seeking or conservation action.
\end{itemize}

This proposed pathway offers one interpretation of how embodied interaction may support pro-environmental orientation, with each stage informed by the empirical patterns observed in our evaluation. Rather than demonstrating a causal sequence, the framework highlights how first-person perspective, identification, affective connection, and curiosity may relate within the broader embodied interactive VR experience. The findings suggest that its value lies less in increasing factual learning than in changing how learners relate emotionally and motivationally to environmental information.

\subsection{Design Principles for Immersive Environmental Education}

Beyond the specific pangolin and shark scenarios, our findings suggest several transferable design principles for future immersive environmental education systems.

\begin{enumerate}
    \item \textbf{Target affective and motivational outcomes:} Our results suggest that embodied interactive VR is not necessarily superior to lecture-style video for factual knowledge acquisition. Its Holm-adjusted differences were strongest for empathy and domain-specific curiosity. Nature connectedness, perceived environmental awareness, and general curiosity showed unadjusted trends but not multiplicity-adjusted effects; environmental-attitude gains remained inconclusive. Embodied interactive VR may therefore be particularly useful when the educational goal extends beyond information transfer toward emotional engagement and personal relevance. Designers should therefore use VR not simply as a more engaging way to deliver facts, but as a medium for cultivating emotional connection and personal relevance.

    \item \textbf{Strengthen non-human identification:} Experiencing an ecosystem through a non-human, first-person perspective may support stronger identification than observing it from a distance. The largest Medium effect appeared in associative empathy, suggesting that the broader embodied interactive experience helped participants feel closer to and more identified with the non-human subject. Future systems can therefore prioritize perspective alignment, species-specific movement, and embodied role-taking rather than presenting animals only as external objects of observation.

	\item \textbf{Make threats experiential:} Directly encountering threats such as poaching, bycatch, or pollution may make environmental issues feel more immediate and personally relevant. Instead of only explaining ecological harm, immersive systems can allow users to experience how such threats constrain movement, create vulnerability, or affect survival from a non-human perspective. Action-contingent consequences, such as threat avoidance or sensory feedback following pollution exposure (e.g., visual distortions from eating plastic), can connect abstract environmental concepts with first-person experience.

	\item \textbf{Anchor emotion with facts:} Lecture-style video supported substantial factual knowledge gains, while embodied interactive VR showed Holm-adjusted advantages in empathy and domain-specific curiosity. Environmental education may therefore benefit from combining clear informational content with emotionally meaningful experiences. Summary screens, debriefing, or reflection prompts can help connect embodied experiences back to explicit conservation knowledge.

	\item \textbf{Preserve core design elements across ecosystems:} EcoShift VR demonstrates how a common embodied interaction structure can be implemented across two distinct ecological contexts while adapting locomotion, environmental threats, and species-specific content. The absence of statistically significant Ecosystem main effects or Medium $\times$ Ecosystem interactions after Holm correction suggests that this approach may be adaptable across different ecological settings, although the findings do not establish equivalent effects or broader generalizability. Designers can therefore consider adapting the approach to different species and habitats while preserving core design elements such as first-person perspective-taking, species-specific locomotion, direct interaction with environmental threats, and clear links between user actions and ecological consequences. 
    
\end{enumerate}

Together, these principles position embodied interactive VR as a complement to traditional environmental education rather than a replacement. Its value lies less in transmitting more facts and more in making environmental issues felt, embodied, and personally meaningful.

\subsection{Limitations and Future Expansions}

This study compared an embodied interactive VR experience with a passive lecture-style informational video. Because immersion, embodiment, agency, and interaction varied jointly between conditions, the present design cannot determine which individual component produced the observed differences. Future work should therefore manipulate these features more systematically rather than relying only on an intermediate 360-degree video condition. In particular, interaction could be treated as an independent variable (passive vs. interactive) alongside interface or presentation format (e.g., 2D vs. immersive 3D/VR) and ecosystem. Such a factorial design would help determine whether similar affective and motivational outcomes could be produced by an interactive 2D system, or whether immersive first-person embodiment provides additional benefits beyond interaction itself. The modest sample size ($N=40$; $n=10$ per condition) limits the precision with which smaller between-condition and interaction effects can be estimated, and the predominantly university-based sample may limit generalizability to broader populations. Testing 13 overlapping outcomes raises the family-wise false-positive risk; after Holm correction, the robust Medium findings narrowed to the three empathy subscales and a domain-specific curiosity composite. The original evidence for INS gain, perceived awareness, curiosity gain, and overall inquisitiveness was not sufficient under family-wise control. Because some measures share items (e.g., curiosity components and their composite), adjusted tests are not independent, and correction may be conservative; this does not justify interpreting adjusted nonsignificant outcomes as established effects. Analyses and effect sizes should be replicated in a larger, adequately powered study with prespecified primary endpoints. The VR-only correlations are also exploratory and cannot establish a mechanism. Future studies should therefore use larger and more diverse samples and examine additional species and ecological contexts. Finally, because the present study measured immediate post-experience responses rather than observed conservation behavior, longitudinal follow-ups and behavioral outcome measures---such as voluntary information-seeking, donation choices, or petition sign-ups---are needed to determine whether the observed affective and motivational responses translate into sustained conservation engagement.

%% file: 9_ConclusionV2_final.tex
\section{Conclusion}

This study shows that embodied interactive VR can complement traditional environmental education by supporting personally engaging encounters with conservation issues. Both embodied interactive VR and lecture-style informational video produced significant within-condition factual knowledge gains, with no significant Medium effect on knowledge gain. After Holm--Bonferroni correction across the 13 Medium-effect tests, embodied interactive VR showed significantly higher scores on all three state-empathy subscales (affective, cognitive, and associative) and the domain-specific curiosity composite. Other initially significant differences in nature connectedness, perceived environmental awareness, general curiosity gain, and overall inquisitiveness did not survive correction. Environmental-attitude gains followed the same directional pattern but remained inconclusive. Together, these findings suggest that the primary educational value of embodied interactive VR lies less in factual recall and more in supporting emotional and motivational engagement with conservation issues through a broader interactive, first-person embodied experience. 

The EcoShift VR framework was implemented across both terrestrial and marine scenarios while preserving a common embodied interaction structure. Neither Ecosystem main effects nor Medium $\times$ Ecosystem interactions remained statistically significant after Holm correction. However, the small sample size ($N=40$; $n=10$ per experimental cell) limits the ability to detect ecosystem-dependent differences and does not establish equivalence or broad generalizability across ecological contexts. Furthermore, because immersion, embodiment, agency, and interaction varied jointly between the experimental media, the present study cannot isolate the independent contribution of any single feature.

Embodied interactive VR should therefore be viewed as a complement to conventional instructional media, particularly when educational goals extend beyond knowledge acquisition toward fostering empathy for wildlife and interest in conservation. Future work should examine whether these short-term affective and motivational responses persist over time and translate into observable conservation behavior. It should also independently manipulate interactivity, presentation medium, and ecological context, for example by comparing passive and interactive experiences across 2D and immersive 3D/VR presentations in terrestrial and marine scenarios. Such comparisons could determine whether interactive 2D systems reproduce some of the observed benefits or whether immersive first-person embodiment provides additional advantages. Overall, EcoShift VR offers evidence that embodied interactive experiences can support empathy and domain-specific curiosity alongside factual learning, while larger confirmatory studies are needed to establish the broader set of potential affective benefits, including their robustness and generalizability.

%% file: 10_Acknowledgements.tex
\begin{acks}
The authors thank Malhotra Arnav for his constructive feedback on the VR experience. We also thank Emil Sunnerdahl for his contributions to the original course project.
\end{acks}

%% file: 11_Appendices.tex
\appendix

\section*{APPENDICES}

\section{Representative Treatment Materials}
\label{app:treatment_materials}

\begin{figure}[H]
    \centering
    \begin{tabular}{cc}
        \includegraphics[width=0.38\textwidth]{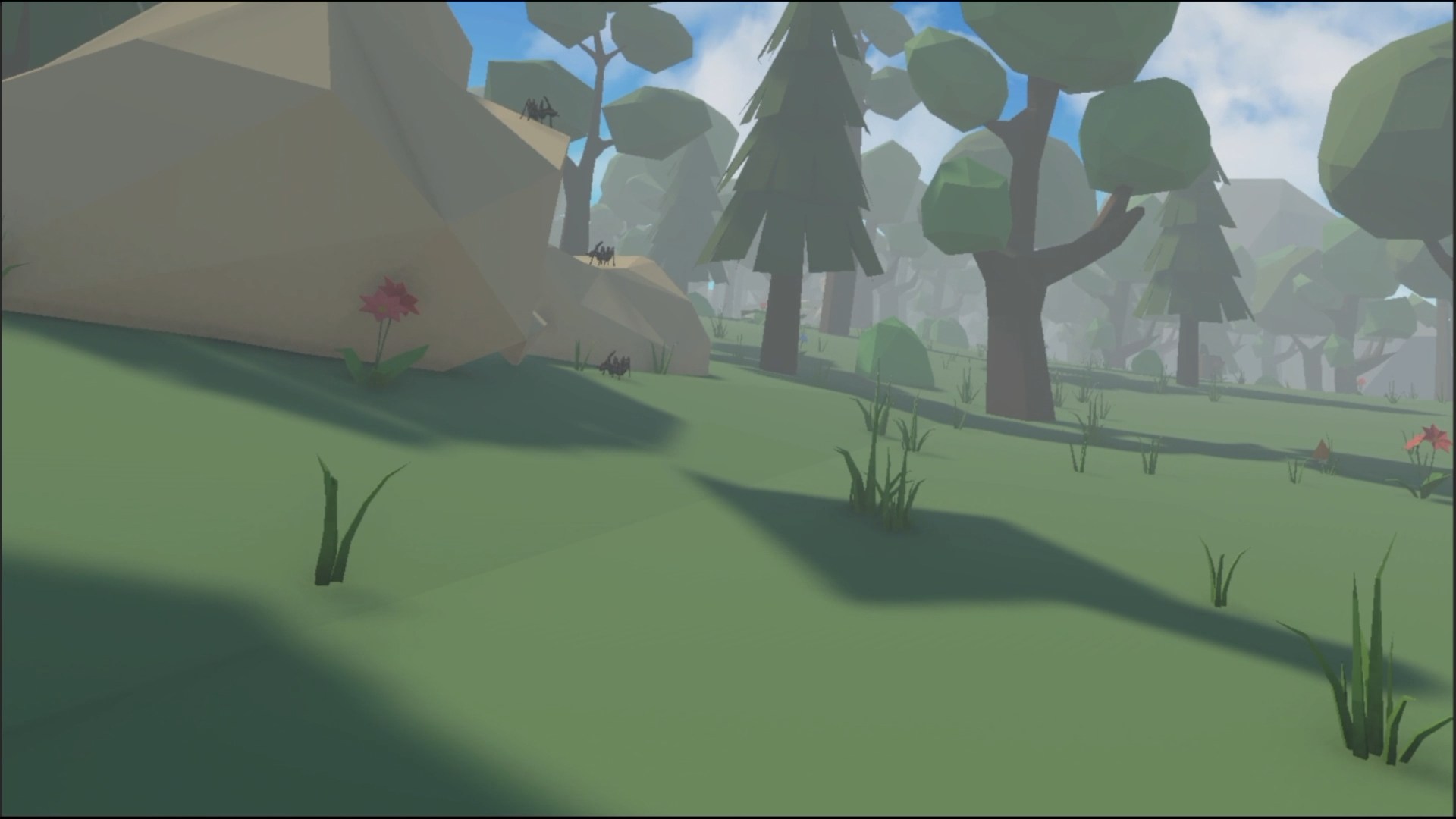} &
        \includegraphics[width=0.38\textwidth]{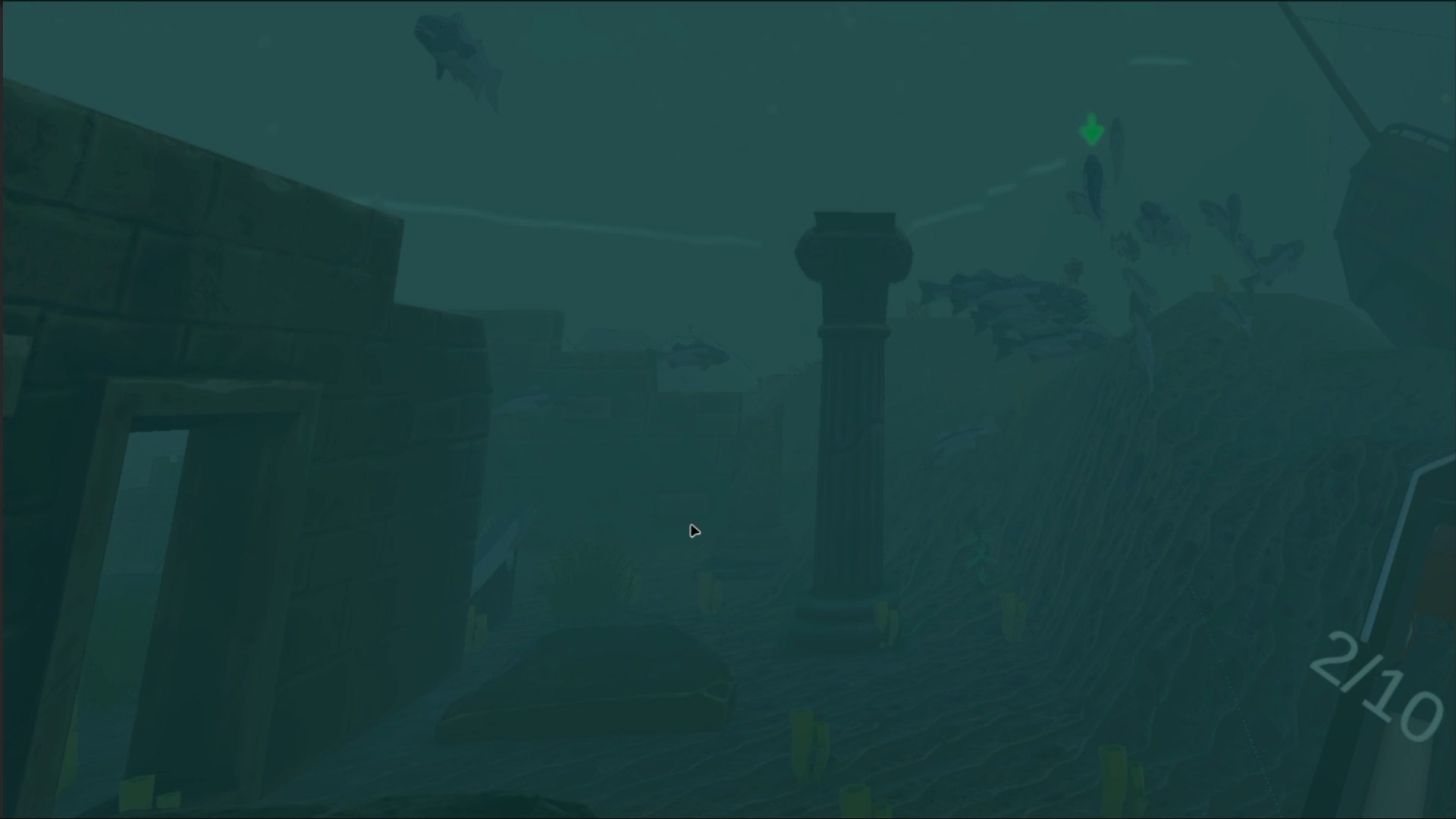} \\[-2pt]
        \scriptsize (a) Pangolin exploration and foraging &
        \scriptsize (b) Shark exploration and foraging \\[5pt]

        \includegraphics[width=0.38\textwidth]{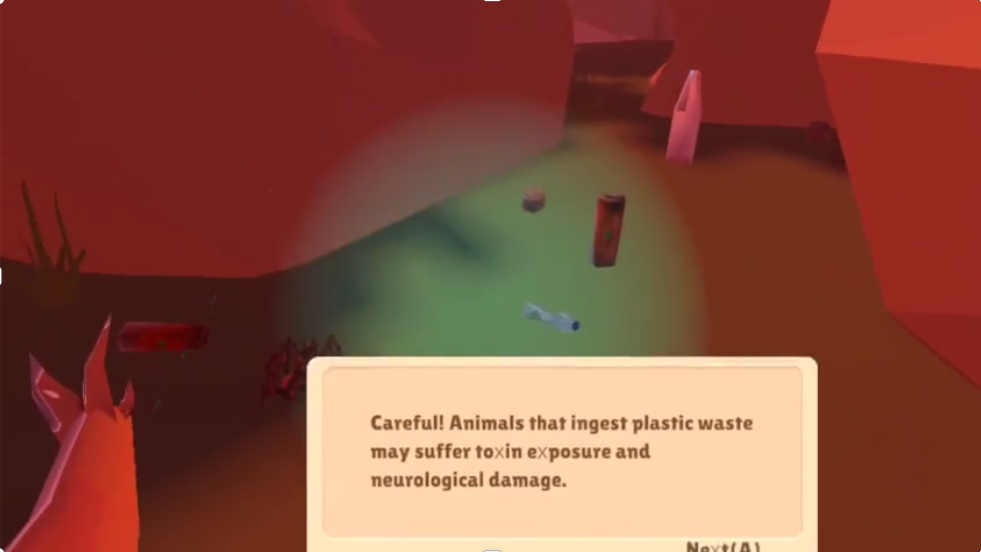} &
        \includegraphics[width=0.38\textwidth]{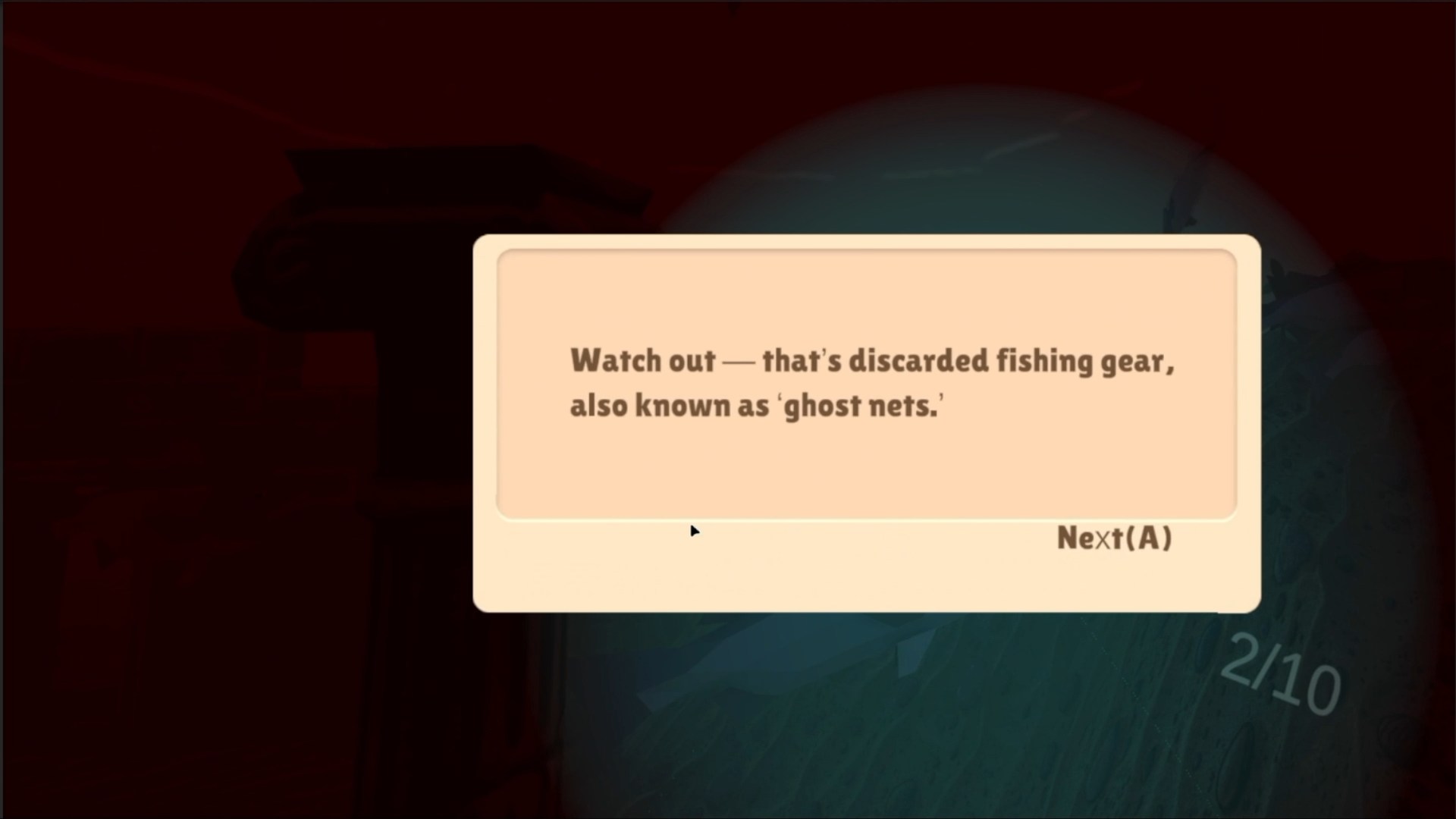} \\[-2pt]
        \scriptsize (c) Pangolin pollution consequence feedback &
        \scriptsize (d) Shark environmental hazard feedback \\[5pt]

        \includegraphics[width=0.38\textwidth]{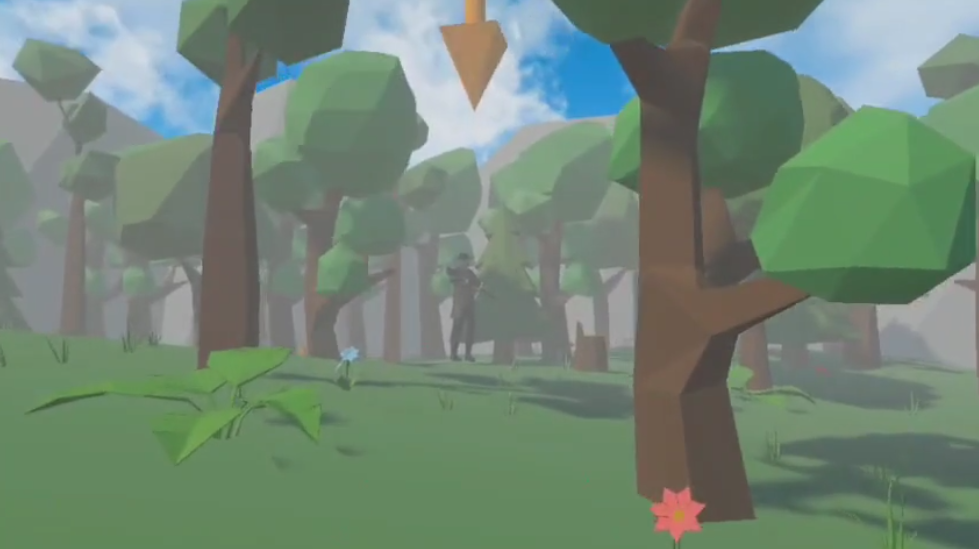} &
        \includegraphics[width=0.38\textwidth]{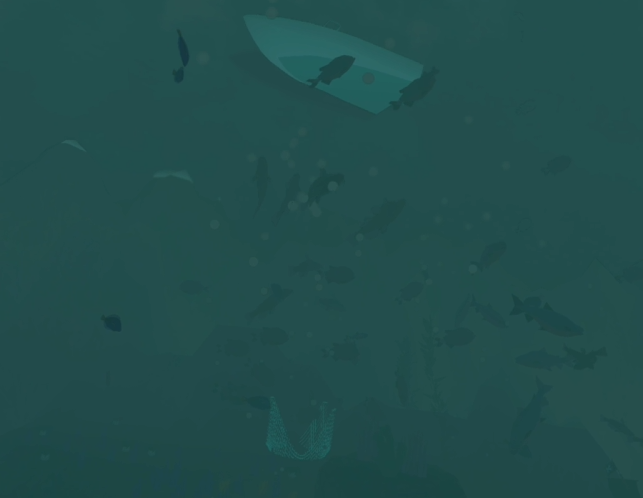} \\[-2pt]
        \scriptsize (e) Pangolin poaching-threat encounter &
        \scriptsize (f) Shark bycatch-threat encounter
    \end{tabular}

    \caption{\textbf{Representative gameplay screen captures from the two VR scenarios.}
    The terrestrial and marine experiences followed a parallel structure while adapting the
    environment, locomotion, and threat encounters to the embodied animal. The upper row
    shows ordinary exploration or foraging scenes, the middle row shows hazard or pollution
    feedback, and the lower row shows the species-specific conservation threat encountered
    in each scenario.}

    \Description{Six representative gameplay screen captures from EcoShift VR arranged in
    three rows. The left column shows the terrestrial pangolin scenario and the right
    column shows the marine shark scenario. The rows depict exploration or foraging,
    pollution or hazard feedback, and the final species-specific threat encounter
    involving a poacher or fishing-net bycatch.}

    \label{fig:app_vr_gameplay}
\end{figure}

\begin{figure}[H] 
    \centering 
    \begin{tabular}{cc} 
        \includegraphics[width=0.35\textwidth]{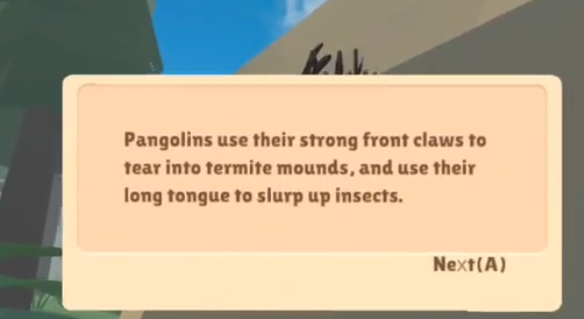} & 
        \includegraphics[width=0.35\textwidth]{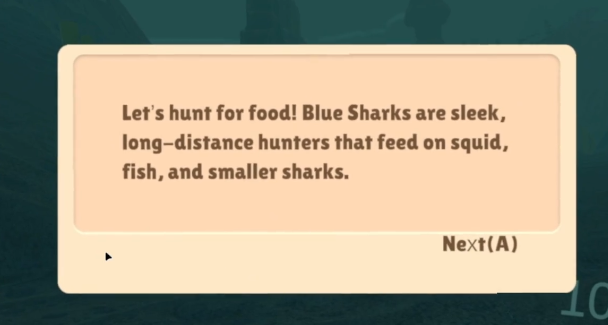} \\[-2pt] 
        \scriptsize (a) Pangolin feeding information & 
        \scriptsize (b) Shark feeding information \\[5pt] 
 
        \includegraphics[width=0.35\textwidth]{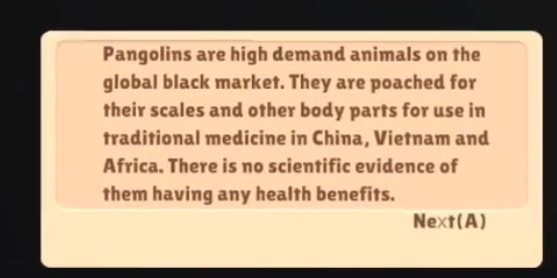} & 
        \includegraphics[width=0.35\textwidth]{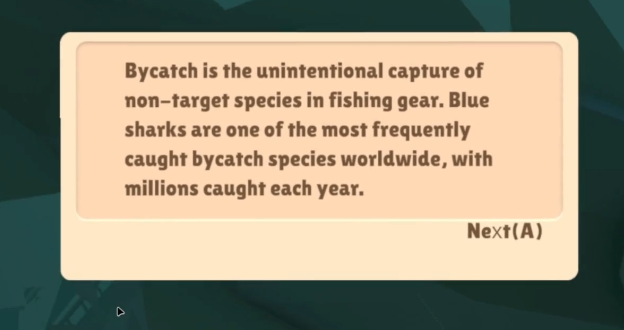} \\[-2pt] 
        \scriptsize (c) Pangolin threat information & 
        \scriptsize (d) Shark threat information \\[5pt]

        \includegraphics[width=0.35\textwidth]{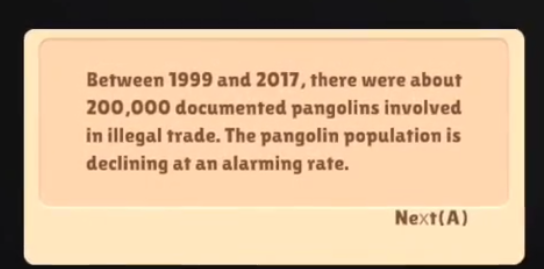} & 
        \includegraphics[width=0.35\textwidth]{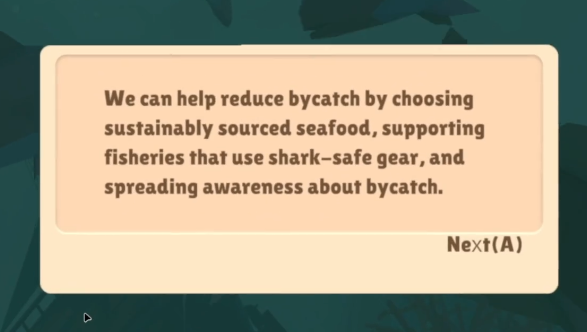} \\[-2pt] 
        \scriptsize (e) Pangolin final reflection information & 
        \scriptsize (f) Shark conservation-action information
    \end{tabular} 

    \caption{\textbf{Examples of contextual knowledge presentation in the VR condition.}
    In-world UI panels presented species-specific information about feeding behaviour,
    environmental threats, and conservation at contextually relevant points in the
    experience. The upper row shows feeding-related instructional panels, while the
    lower two rows illustrate late-stage threat and conservation information presented
    during the educational reflection phase.} 

    \Description{Six representative in-world instructional UI panels in VR arranged in three rows. Paired pangolin and shark panels illustrate feeding information, species-specific environmental threats, and final conservation or reflection information presented during the VR experiences.}
    
    \label{fig:app_vr_panels} 
\end{figure}

\begin{figure}[H] 
    \centering 
    \begin{tabular}{cc} 
        \includegraphics[width=0.45\textwidth]{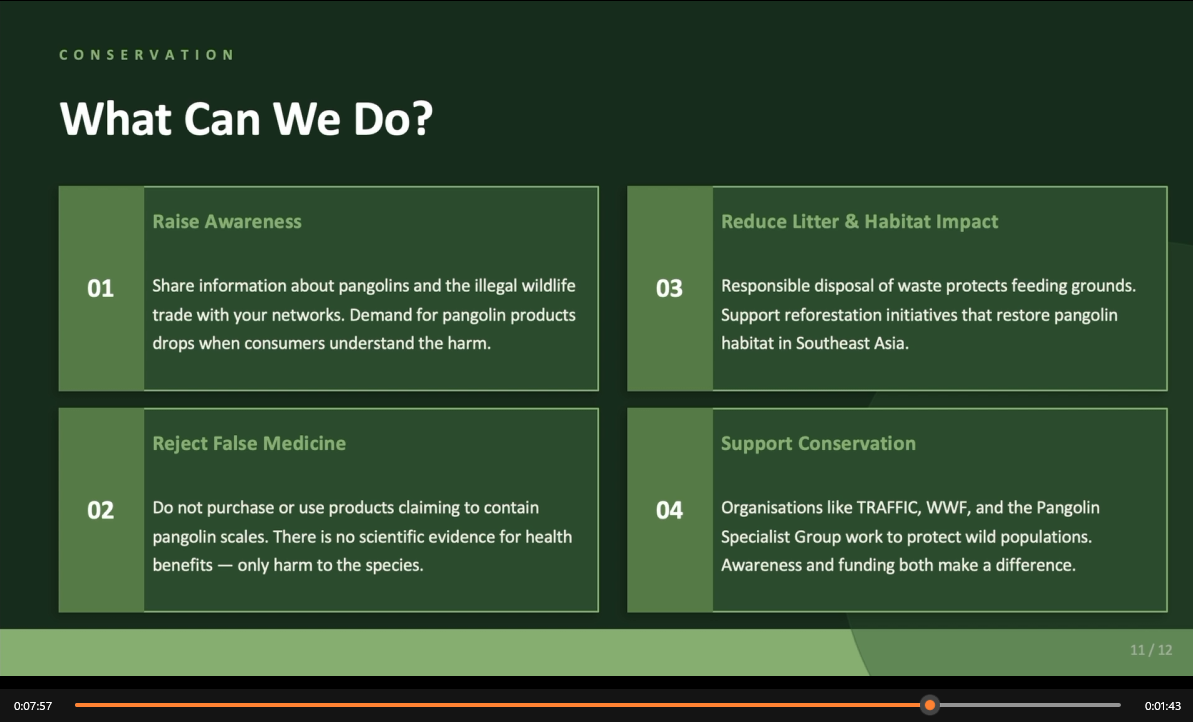} & 
        \includegraphics[width=0.45\textwidth]{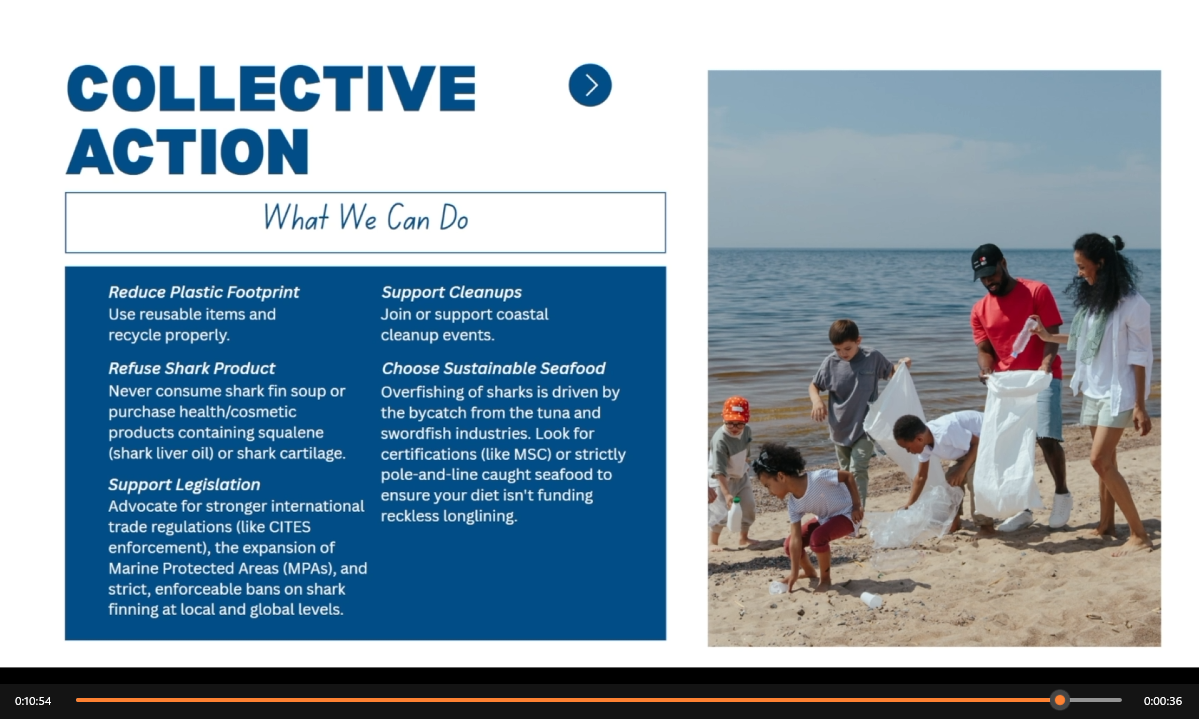} \\[-2pt] 
        \scriptsize (a) Pangolin conservation actions & 
        \scriptsize (b) Shark conservation actions
    \end{tabular} 
    \caption{\textbf{Examples of conservation information in the lecture-style
    video condition.} The terrestrial presentation summarized actions supporting
    pangolin conservation, while the marine presentation presented actions for
    reducing threats to blue sharks and marine ecosystems during the educational summary phase.}

    \Description{Two representative lecture-style video slides shown side by side. The terrestrial slide summarizes actions supporting pangolin conservation, while the marine slide summarizes actions for reducing threats to blue sharks and marine ecosystems.}

    \label{fig:app_video_slides}
\end{figure}

Figure~\ref{fig:app_vr_gameplay} shows representative gameplay screen captures from the terrestrial and marine VR conditions, illustrating exploration, environmental consequences, and species-specific threat encounters. Figure~\ref{fig:app_vr_panels} shows representative in-world instructional user-interface panels from the VR conditions, and
Figure~\ref{fig:app_video_slides} shows representative slides from the corresponding lecture-style video conditions. Together, these materials illustrate both the experiential structure of the VR condition and how comparable conservation content was presented across the two media.

\section{Terrestrial Factual-Knowledge Questions}
\label{app:knowledge_terrestrial}

The terrestrial factual-knowledge measure consisted of 10 researcher-developed multiple-choice questions concerning the Sunda pangolin. The same items were administered before and immediately after the assigned experience for participants in the VR--Terrestrial and Video--Terrestrial conditions. Each item contained four response options and contributed one point
to the total knowledge score, yielding a possible score of 0--10. Items were drawn from factual content presented in both delivery conditions and covered diet, feeding adaptations, ecological role, habitat degradation, pollution, poaching, and illegal wildlife trade.

\begin{enumerate}

    \item \textbf{What is the primary diet of a Sunda Pangolin?}
    \begin{enumerate}
        \item Fruits and seeds
        \item Insects like termites and ants
        \item Small rodents
        \item Roots and tubers
    \end{enumerate}

    \item \textbf{How many insects can a single pangolin consume in a day?}
    \begin{enumerate}
        \item Up to 2,000
        \item Up to 20,000
        \item Up to 200,000
        \item Up to 1 million
    \end{enumerate}

    \item \textbf{Which physical adaptation allows a pangolin to extract food
    from narrow tunnels?}
    \begin{enumerate}
        \item A long, specialized tongue
        \item A short, wide beak
        \item Large, sharp teeth
        \item Pincers on its front legs
    \end{enumerate}

    \item \textbf{How do pangolins contribute to the health of the soil in
    their ecosystem?}
    \begin{enumerate}
        \item By spreading seeds through their waste
        \item By creating burrows that aerate the soil and improve water flow
        \item By clearing away dead trees
        \item They do not significantly affect the soil
    \end{enumerate}

    \item \textbf{What ecological role do pangolins play?}
    \begin{enumerate}
        \item They hunt larger predators to keep populations in check
        \item They maintain the temperature of the forest floor
        \item They prevent forest fires by eating dry grass
        \item They help regulate insect populations and prevent
        overconsumption of leaf litter
    \end{enumerate}

    \item \textbf{According to current estimates, approximately how many
    pangolins have been poached in the last decade?}
    \begin{enumerate}
        \item 10,000
        \item 100,000
        \item 500,000
        \item 1 million
    \end{enumerate}

    \item \textbf{What is the primary reason pangolins are targeted by
    poachers?}
    \begin{enumerate}
        \item For their meat as a common household staple
        \item For their scales and body parts used in traditional medicine
        \item Because they are considered a dangerous pest to farmers
        \item To be sold as exotic pets
    \end{enumerate}

    \item \textbf{What does scientific evidence say about the medicinal use of
    pangolin parts?}
    \begin{enumerate}
        \item They are effective for treating neurological conditions
        \item They are effective for treating skin conditions
        \item There is no scientific evidence supporting health benefits
        \item They are effective only when combined with specific herbs
    \end{enumerate}

    \item \textbf{What is a major consequence when a pangolin accidentally
    ingests plastic waste?}
    \begin{enumerate}
        \item It helps them break down food in their stomach
        \item The plastic passes harmlessly through their system
        \item They suffer from toxin exposure and neurological damage
        \item It strengthens the keratin in their scales
    \end{enumerate}

    \item \textbf{If a pangolin's primary food source becomes scarce due to
    habitat degradation, what is the most likely outcome?}
    \begin{enumerate}
        \item It quickly adapts to eating fruits and plants
        \item It migrates to urban areas to find alternative food
        \item It struggles to switch food sources and is severely affected
        \item It enters a dormant state until the habitat recovers
    \end{enumerate}

\end{enumerate}

\section{Marine Factual-Knowledge Questions}
\label{app:knowledge_marine}

The marine factual-knowledge measure consisted of 10 researcher-developed multiple-choice questions concerning the blue shark. The same items were administered before and immediately after the assigned
experience for participants in the VR--Marine and Video--Marine conditions. Each item contained four response options and contributed one point to the total knowledge score, yielding a possible score of 0--10. Items were drawn
from factual content presented in both delivery conditions and covered species adaptations, diet, migration, marine pollution, bycatch, commercial fishing, and environmental threats.

\begin{enumerate}

    \item \textbf{What physical feature allows Blue Sharks to cruise vast
    distances with minimal effort?}
    \begin{enumerate}
        \item A powerful tail fin that propels them at high speed
        \item Long pectoral fins that act like glider wings
        \item Streamlined teeth that reduce water resistance
        \item An extra set of gills that increases oxygen intake
    \end{enumerate}

    \item \textbf{What is ``bycatch'' in the context of commercial fishing?}
    \begin{enumerate}
        \item Fish that are too small to sell at market
        \item The capture of sharks for their fins
        \item The capture of non-target species in fishing gear
        \item Leftover fish parts sold after processing
    \end{enumerate}

    \item \textbf{What types of fishing gear are Blue Sharks most commonly
    entangled in?}
    \begin{enumerate}
        \item Harpoons and spear guns
        \item Longlines and drift nets set for tuna and swordfish
        \item Underwater cages and fish traps
        \item Tidal nets anchored to the shoreline
    \end{enumerate}

    \item \textbf{What do Blue Sharks primarily feed on?}
    \begin{enumerate}
        \item Plankton and krill
        \item Squid, fish, and smaller sharks
        \item Coral polyps and sea urchins
        \item Jellyfish and crustaceans
    \end{enumerate}

    \item \textbf{Approximately how many Blue Sharks are killed each year,
    mostly as bycatch?}
    \begin{enumerate}
        \item 500,000
        \item 2 million
        \item 20 million
        \item 200 million
    \end{enumerate}

    \item \textbf{What harmful substances have been found accumulated in Blue
    Shark tissue?}
    \begin{enumerate}
        \item Excess salt and calcium deposits
        \item Microplastics and heavy metals like mercury
        \item Radioactive isotopes from nuclear waste
        \item Nitrogen compounds from agricultural runoff
    \end{enumerate}

    \item \textbf{Why are Blue Sharks particularly prone to ingesting ocean
    litter?}
    \begin{enumerate}
        \item They have poor eyesight and mistake litter for prey
        \item Their curious nature as opportunistic predators
        \item They are attracted to the bright colours of plastic debris
        \item They deliberately eat plastic to aid digestion
    \end{enumerate}

    \item \textbf{What sensory adaptation allows Blue Sharks to detect prey in
    the ocean?}
    \begin{enumerate}
        \item Infrared-sensing pits along their jaw
        \item Echolocation using clicks and pulses
        \item Electroreceptors called ampullae of Lorenzini
        \item Chemoreceptors in their dorsal fin
    \end{enumerate}

    \item \textbf{How does noise from commercial fishing boats affect marine
    animals?}
    \begin{enumerate}
        \item It attracts them toward the boats for easier capture
        \item It disrupts how they communicate, navigate, and find food
        \item It causes permanent hearing loss in all nearby species
        \item It only affects mammals like dolphins, not sharks
    \end{enumerate}

    \item \textbf{How far can a single Blue Shark migrate across the ocean?}
    \begin{enumerate}
        \item Up to 500 kilometres
        \item Up to 2,000 kilometres
        \item Up to 9,000 kilometres
        \item Up to 25,000 kilometres
    \end{enumerate}

\end{enumerate}

\section{Inquisitiveness Items}
\label{app:inquisitiveness}

Inquisitiveness was assessed using four researcher-adapted state items informed by the Joyous Exploration dimension of the Five-Dimensional Curiosity Scale \cite{kashdan2018curiosity}. The items were adapted to the environmental-learning
context rather than reproduced verbatim from the original trait measure. All items used a 5-point response scale.

\subsection{Pre- and Post-Experience Items}

The following two items were administered both before and immediately after the
assigned experience:

\begin{enumerate}
    \item \textbf{Curiosity:}
    ``Right now, I feel curious to learn more about wildlife and ecosystems.''

    \begin{itemize}
        \item 1 = Strongly Disagree
        \item 2
        \item 3
        \item 4
        \item 5 = Strongly Agree
    \end{itemize}

    \item \textbf{Eagerness:}
    ``Right now, I feel eager to explore environmental topics.''

    \begin{itemize}
        \item 1 = Strongly Disagree
        \item 2
        \item 3
        \item 4
        \item 5 = Strongly Agree
    \end{itemize}
\end{enumerate}

The two item scores were summed to form the pre/post
\emph{Inquisitiveness composite} (range 2--10). Change scores were calculated
as post-experience minus pre-experience.

\subsection{Post-Experience Domain-Specific Items}

Two additional items were administered after the assigned experience:

\begin{enumerate}
    \setcounter{enumi}{2}

    \item \textbf{Animal-Specific Curiosity:}
    ``I feel a strong urge to find out more about the specific animal I just
    experienced.''

    \begin{itemize}
        \item 1 = Strongly Disagree
        \item 2
        \item 3
        \item 4
        \item 5 = Strongly Agree
    \end{itemize}

    \item \textbf{Threat-Learning Curiosity:}
    ``I want to learn more about how pollution and poaching/bycatch affect
    different species.''

    \begin{itemize}
        \item 1 = Strongly Disagree
        \item 2
        \item 3
        \item 4
        \item 5 = Strongly Agree
    \end{itemize}
\end{enumerate}

The two post-experience domain-specific items were averaged to form the
\emph{Domain-Specific Curiosity composite} (range 1--5).


\section{Detailed Descriptive Statistics and Paired Comparisons}
\label{app:descriptives}

This section provides detailed group-level descriptive statistics underlying the distributions shown in Section~\ref{sec:results}. For ordinal and Likert-derived measures, descriptive statistics are reported as Median [IQR]. Paired-samples $t$-tests and Cohen's $d_z$ are retained for the planned pre--post comparisons. Knowledge quiz scores are objective summed scores and are reported using Mean (SD).

\subsection{Knowledge Quiz Scores}

\begin{table}[h]
\centering
\caption{Knowledge Quiz Scores by Condition (/10), Mean (SD)}
\label{tab:app_knowledge}
\small
\setlength{\tabcolsep}{6pt}
\begin{tabular}{lccccc}
\hline
\textbf{Group} &
\textbf{Pre} &
\textbf{Post} &
\textbf{Gain} &
\textbf{$p$} &
\textbf{$d_z$} \\
\hline
VR-T  & 6.60 (1.51) & 8.20 (1.32) & +1.60 (1.78) & .019 & 0.90 \\
Vid-T & 7.40 (1.35) & 9.70 (0.67) & +2.30 (1.64) & .002 & 1.41 \\
VR-M  & 4.90 (1.52) & 8.10 (1.29) & +3.20 (1.69) & $<$.001 & 1.90 \\
Vid-M & 4.80 (2.04) & 7.90 (1.52) & +3.10 (2.42) & .003 & 1.28 \\
\hline
\end{tabular}
\begin{minipage}{0.8\textwidth}
\scriptsize
\textit{Note.} T = Terrestrial; M = Marine; Vid = Video.
$p$ values are from paired-samples $t$-tests.
$d_z$ denotes paired-samples Cohen's effect size.
\end{minipage}
\end{table}

\subsection{Pre--Post Ordinal and Likert-Derived Measures}

\begin{table}[H]
\centering
\caption{Pre--Post Measures by Condition, Median [IQR]}
\label{tab:app_prepost_likert}
\scriptsize
\setlength{\tabcolsep}{3.5pt}
\begin{tabular}{llccccc}
\hline
\textbf{Measure} &
\textbf{Group} &
\textbf{Pre} &
\textbf{Post} &
\textbf{Gain} &
\textbf{$p$} &
\textbf{$d_z$} \\
\hline

Environmental attitudes
& VR-T
& 14.50 [12.00, 15.75]
& 16.00 [14.50, 17.50]
& 1.50 [0.25, 3.50]
& .010 & 1.03 \\

& Vid-T
& 11.00 [9.25, 12.75]
& 11.50 [10.00, 12.75]
& 0.00 [0.00, 1.00]
& .239 & 0.40 \\

& VR-M
& 13.50 [10.50, 15.75]
& 15.50 [15.00, 16.00]
& 3.00 [0.00, 4.00]
& .007 & 1.11 \\

& Vid-M
& 13.00 [11.00, 16.00]
& 15.00 [11.00, 18.25]
& 0.50 [0.00, 2.50]
& .077 & 0.63 \\
\hline

INS / nature connectedness
& VR-T
& 4.00 [3.25, 4.75]
& 5.00 [5.00, 5.75]
& 1.00 [1.00, 1.75]
& .022 & 0.87 \\

& Vid-T
& 3.50 [3.00, 4.00]
& 4.00 [4.00, 4.00]
& 0.00 [0.00, 1.00]
& .052 & 0.71 \\

& VR-M
& 4.00 [4.00, 4.00]
& 5.50 [5.00, 6.00]
& 1.50 [1.00, 2.00]
& .001 & 1.45 \\

& Vid-M
& 3.50 [3.00, 5.00]
& 4.50 [4.00, 5.00]
& 0.00 [0.00, 1.00]
& .066 & 0.66 \\
\hline

Curiosity
& VR-T
& 4.00 [4.00, 4.00]
& 4.00 [4.00, 4.00]
& 0.00 [0.00, 0.00]
& .373 & 0.30 \\

& Vid-T
& 4.00 [3.00, 4.00]
& 3.00 [3.00, 4.00]
& 0.00 [-0.75, 0.00]
& .343 & -0.32 \\

& VR-M
& 3.50 [3.00, 4.00]
& 4.00 [4.00, 4.00]
& 1.00 [0.00, 1.00]
& .051 & 0.71 \\

& Vid-M
& 4.00 [3.25, 5.00]
& 4.00 [3.25, 4.00]
& 0.00 [-0.75, 0.00]
& .343 & -0.32 \\
\hline

Eagerness
& VR-T
& 4.00 [3.25, 4.00]
& 4.00 [4.00, 4.75]
& 0.50 [0.00, 1.00]
& .173 & 0.47 \\

& Vid-T
& 3.00 [3.00, 4.00]
& 4.00 [3.00, 4.75]
& 0.00 [0.00, 0.75]
& .343 & 0.32 \\

& VR-M
& 4.00 [3.00, 4.00]
& 4.00 [4.00, 4.00]
& 0.50 [0.00, 1.00]
& .213 & 0.42 \\

& Vid-M
& 4.00 [3.25, 5.00]
& 4.00 [3.25, 4.00]
& 0.00 [-0.75, 0.00]
& .343 & -0.32 \\
\hline

Inquisitiveness composite
& VR-T
& 8.00 [7.25, 8.00]
& 8.00 [8.00, 8.75]
& 0.50 [0.00, 1.00]
& .240 & 0.40 \\

& Vid-T
& 7.00 [6.25, 7.75]
& 7.00 [6.00, 8.75]
& 0.00 [0.00, 0.00]
& 1.000 & 0.00 \\

& VR-M
& 7.50 [6.00, 8.00]
& 8.00 [8.00, 8.00]
& 1.50 [0.00, 2.00]
& .111 & 0.56 \\

& Vid-M
& 8.00 [6.50, 10.00]
& 8.00 [6.50, 8.00]
& 0.00 [-1.50, 0.00]
& .343 & -0.32 \\
\hline
\end{tabular}

\begin{minipage}{0.9\textwidth}
\scriptsize
\textit{Note.} Environmental attitudes are the revised four-item composite (range 4--20) and do not include INS. INS is analyzed separately as nature connectedness. Curiosity and Eagerness use 1--5 scales; their summed Inquisitiveness composite ranges from 2--10. $p$ values correspond to the planned paired-samples $t$-tests; Median [IQR] values are provided to describe the ordinal response distributions.
\end{minipage}
\end{table}

\begin{table}[htbp]
\centering
\caption{Paired pre--post comparisons: original and Holm-adjusted $p$-values across four experimental cells per outcome ($\alpha=.05$).}
\label{tab:holm_paired}
\scriptsize
\setlength{\tabcolsep}{2.5pt}
\begin{tabular}{@{}p{0.30\linewidth}lccp{0.19\linewidth}@{}}
\hline
\textbf{Outcome} & \textbf{Condition} & \textbf{Original $p$} & \textbf{$p_{\mathrm{Holm}}$} & \textbf{Conclusion} \\
\hline
Knowledge gain & VR-T & $.0191$ & $.0191$ & \textbf{Retained} \\
Knowledge gain & Vid-T & $.0016$ & $.0048$ & \textbf{Retained} \\
Knowledge gain & VR-M & $.0002$ & $.0008$ & \textbf{Retained} \\
Knowledge gain & Vid-M & $.0029$ & $.0058$ & \textbf{Retained} \\
\hline
Environmental attitudes & VR-T & $.0101$ & $.0303$ & \textbf{Retained} \\
Environmental attitudes & Vid-T & $.239$ & $.239$ & Not significant \\
Environmental attitudes & VR-M & $.0068$ & $.0270$ & \textbf{Retained} \\
Environmental attitudes & Vid-M & $.0774$ & $.155$ & Not significant \\
\hline
INS gain & VR-T & $.0220$ & $.0659$ & Lost significance \\
INS gain & Vid-T & $.0522$ & $.104$ & Not significant \\
INS gain & VR-M & $.0013$ & $.0053$ & \textbf{Retained} \\
INS gain & Vid-M & $.0662$ & $.104$ & Not significant \\
\hline
Curiosity & VR-T & $.373$ & $1.000$ & Not significant \\
Curiosity & Vid-T & $.343$ & $1.000$ & Not significant \\
Curiosity & VR-M & $.0510$ & $.204$ & Not significant \\
Curiosity & Vid-M & $.343$ & $1.000$ & Not significant \\
\hline
Eagerness & VR-T & $.173$ & $.691$ & Not significant \\
Eagerness & Vid-T & $.343$ & $.691$ & Not significant \\
Eagerness & VR-M & $.213$ & $.691$ & Not significant \\
Eagerness & Vid-M & $.343$ & $.691$ & Not significant \\
\hline
Inquisitiveness composite & VR-T & $.240$ & $.721$ & Not significant \\
Inquisitiveness composite & Vid-T & $1.000$ & $1.000$ & Not significant \\
Inquisitiveness composite & VR-M & $.111$ & $.445$ & Not significant \\
Inquisitiveness composite & Vid-M & $.343$ & $.721$ & Not significant \\
\hline
\end{tabular}
\par\smallskip
\parbox{\linewidth}{\scriptsize\textit{Note.} Six separate four-test families were defined by pre--post outcome. Two-sided paired $t$-test $p$-values were recomputed from the updated original difference-score means, standard deviations, and $n=10$ per group, then adjusted with Holm--Bonferroni using unrounded values. T = Terrestrial; M = Marine; Vid = Video.}
\end{table}

\subsection{Post-Experience Measures}

\begin{table}[H]
\centering
\caption{Post-Experience Measures by Condition, Median [IQR]}
\label{tab:app_postonly}
\scriptsize
\setlength{\tabcolsep}{5pt}
\begin{tabular}{llc}
\hline
\textbf{Measure} & \textbf{Group} & \textbf{Median [IQR]} \\
\hline

Perceived environmental awareness & VR-T  & 4.50 [4.00, 4.92] \\
                                   & Vid-T & 3.67 [3.33, 4.25] \\
                                   & VR-M  & 4.00 [4.00, 4.50] \\
                                   & Vid-M & 4.00 [3.33, 4.58] \\
\hline

Affective empathy & VR-T  & 3.00 [2.62, 3.38] \\
                   & Vid-T & 1.75 [1.50, 2.38] \\
                   & VR-M  & 3.25 [2.62, 3.50] \\
                   & Vid-M & 3.00 [2.12, 3.38] \\
\hline

Cognitive empathy & VR-T  & 3.33 [3.00, 3.67] \\
                   & Vid-T & 2.00 [1.75, 2.67] \\
                   & VR-M  & 3.67 [3.00, 3.67] \\
                   & Vid-M & 3.00 [2.17, 3.25] \\
\hline

Associative empathy & VR-T  & 3.33 [3.00, 3.67] \\
                     & Vid-T & 0.83 [0.08, 1.58] \\
                     & VR-M  & 3.17 [3.00, 3.83] \\
                     & Vid-M & 2.33 [0.50, 3.00] \\
\hline

Animal-specific curiosity & VR-T  & 4.00 [4.00, 5.00] \\
                           & Vid-T & 3.50 [3.00, 4.00] \\
                           & VR-M  & 4.00 [4.00, 4.00] \\
                           & Vid-M & 3.00 [2.00, 4.75] \\
\hline

Threat-learning curiosity & VR-T  & 4.50 [4.00, 5.00] \\
                           & Vid-T & 3.00 [2.25, 4.00] \\
                           & VR-M  & 4.00 [4.00, 4.00] \\
                           & Vid-M & 4.00 [3.25, 4.00] \\
\hline

Domain-specific curiosity & VR-T  & 4.00 [4.00, 4.88] \\
                           & Vid-T & 3.25 [2.50, 4.00] \\
                           & VR-M  & 4.00 [4.00, 4.00] \\
                           & Vid-M & 3.25 [2.62, 4.38] \\
\hline
\end{tabular}

\begin{minipage}{0.9\textwidth}
\scriptsize
\textit{Note.} Perceived environmental awareness is a composite formed by averaging three post-experience 1--5 items; the table reports the median [IQR] of this composite. State Empathy subscales use 0--4 response scales. Animal-specific and threat-learning curiosity use 1--5 response scales; domain-specific curiosity is formed by averaging those two items, with its median [IQR] reported here.
\end{minipage}
\end{table}

\subsection{Supplementary Between-Group Effect Sizes}
\label{app:curiosity_effectsizes}

\begin{table}[H]
\centering
\caption{Between-Group Cohen's $d$ for Post-Experience Curiosity Items}
\label{tab:curiosity_items_CohenD}
\small
\setlength{\tabcolsep}{4pt}
\begin{tabular}{lcc}
\hline
& \textbf{Medium $d$} & \textbf{Ecosystem $d$} \\
\hline
Wildlife/ecosystem curiosity     & 0.671 & 0.127 \\
Environmental-topic eagerness    & 0.517 & -0.056 \\
Animal-specific curiosity        & 0.932 & -0.188 \\
Threat-learning curiosity        & 0.921 & 0.104 \\
\hline
\multicolumn{3}{l}{\scriptsize
Note: Positive Medium $d$ indicates VR $>$ Video; positive Ecosystem $d$
indicates Marine $>$ Terrestrial.}
\end{tabular}

\end{table}
Descriptively, the largest Medium effect sizes among the individual post-experience items occurred for animal-specific curiosity ($d=0.93$) and threat-learning curiosity ($d=0.92$). Ecosystem effect sizes were small or negligible across all four items ($|d|\leq0.19$). Within the video conditions, the relative ratings of animal-specific and threat-learning curiosity differed descriptively between terrestrial and marine scenarios; however, these item-level patterns were not subjected to planned within-group contrast tests and are therefore not interpreted as evidence of ecosystem-specific differences.


\section{ANOVA Diagnostics and Influence Screening}
\label{app:diagnostics}

ANOVA assumptions were evaluated for each main outcome using residual-based diagnostics. Shapiro--Wilk tests and Q--Q plots were used to assess residual normality, while median-centered Levene tests were used to assess homogeneity of variance across the four experimental cells. Externally studentized residuals with absolute values greater than 3 and Cook's distances greater than $4/N=.10$ were treated as potential-influence screening flags rather than automatic exclusion criteria. No observations were removed solely on the basis of these diagnostics. The complete diagnostics are summarized in Table~\ref{tab:app_diagnostics} and Table~\ref{tab:app_flagged_ids}.

\begin{table}[H]
\centering
\caption{ANOVA Residual, Variance, and Influence Diagnostics}
\label{tab:app_diagnostics}
\tiny
\setlength{\tabcolsep}{2.4pt}
\begin{tabular}{lcccccccc}
\hline
\textbf{Outcome} &
\textbf{SW $W$} &
\textbf{SW $p$} &
\textbf{Lev. $F$} &
\textbf{Lev. $p$} &
\textbf{Max $|r_{\mathrm{stud}}|$} &
\textbf{$|r_{\mathrm{stud}}|>3$ IDs} &
\textbf{Max Cook $D$} &
\textbf{Cook $D>.10$ IDs} \\
\hline

Knowledge gain
& .961 & .185 & 0.19 & .904 & 2.99 & -- & .204 & 9; 32; 40 \\

Environmental-attitude gain
& .935 & .023 & 0.65 & .590 & 2.68 & -- & .170 & 30 \\

Perceived environmental awareness
& .949 & .069 & 2.71 & .059 & 2.16 & -- & .118 & 30; 35; 36 \\

INS gain
& .825 & $<$.001 & 0.28 & .840 & 5.40 & 1 & .455 & 1; 30 \\

Affective empathy
& .951 & .085 & 1.00 & .404 & 3.27 & 38 & .234 & 36; 38 \\

Cognitive empathy
& .947 & .058 & 0.79 & .507 & 3.22 & 38 & .229 & 14; 30; 36; 38 \\

Associative empathy
& .977 & .594 & 4.70 & .007 & 2.42 & -- & .143 & 14; 30; 35; 38 \\

Curiosity gain
& .850 & $<$.001 & 0.20 & .893 & 5.68 & 1 & .480 & 1 \\

Eagerness gain
& .928 & .014 & 2.59 & .068 & 3.91 & 1 & .304 & 1; 4 \\

Inquisitiveness-composite gain
& .877 & $<$.001 & 1.79 & .166 & 5.03 & 1 & .419 & 1; 4 \\

Animal-specific curiosity
& .953 & .099 & 4.49 & .009 & 2.52 & -- & .154 & 30; 37; 38; 39 \\

Threat-learning curiosity
& .967 & .296 & 1.32 & .282 & 2.32 & -- & .133 & 31; 35; 40 \\

Domain-specific curiosity
& .965 & .251 & 4.22 & .012 & 2.28 & -- & .130 & 30; 31; 37 \\
\hline
\end{tabular}

\begin{minipage}{0.9\textwidth}
\tiny
\textit{Note.} SW = Shapiro--Wilk test of residual normality; Lev. = median-centered Levene test; $r_{\mathrm{stud}}$ = externally studentized residual. Participant IDs identify observations exceeding the stated screening threshold. Cook's $D>.10$ corresponds to the $4/N$ screening rule for $N=40$. These are influence-screening criteria, not deletion rules.
\end{minipage}
\end{table}

\begin{table}[H]
\centering
\caption{Cross-Reference of Participants Flagged by Influence Diagnostics}
\label{tab:app_flagged_ids}
\tiny
\setlength{\tabcolsep}{3pt}
\begin{tabular}{c p{0.35\textwidth} p{0.50\textwidth}}
\hline
\textbf{Participant ID} &
\textbf{$|r_{\mathrm{stud}}|>3$ Outcomes} &
\textbf{Cook $D>.10$ Outcomes} \\
\hline

1 &
INS gain; Curiosity gain; Eagerness gain;
Inquisitiveness-composite gain &
INS gain; Curiosity gain; Eagerness gain;
Inquisitiveness-composite gain \\

4 &
-- &
Eagerness gain; Inquisitiveness-composite gain \\

9 &
-- &
Knowledge gain \\

14 &
-- &
Cognitive empathy; Associative empathy \\

30 &
-- &
Environmental-attitude gain;
Perceived environmental awareness;
INS gain;
Cognitive empathy;
Associative empathy;
Animal-specific curiosity;
Domain-specific curiosity \\

31 &
-- &
Threat-learning curiosity;
Domain-specific curiosity \\

32 &
-- &
Knowledge gain \\

35 &
-- &
Perceived environmental awareness;
Associative empathy;
Threat-learning curiosity \\

36 &
-- &
Perceived environmental awareness;
Affective empathy;
Cognitive empathy \\

37 &
-- &
Animal-specific curiosity;
Domain-specific curiosity \\

38 &
Affective empathy;
Cognitive empathy &
Affective empathy;
Cognitive empathy;
Associative empathy;
Animal-specific curiosity \\

39 &
-- &
Animal-specific curiosity \\

40 &
-- &
Knowledge gain;
Threat-learning curiosity \\
\hline
\end{tabular}

\begin{minipage}{0.9\textwidth}
\tiny
\textit{Note.} This table cross-references participant IDs appearing in the
influence-screening diagnostics in Table~\ref{tab:app_diagnostics}.
$r_{\mathrm{stud}}$ denotes the externally studentized residual.
Cook's $D>.10$ corresponds to the $4/N$ screening threshold for $N=40$.
Flags indicate observations selected for diagnostic inspection and were not
used as automatic exclusion criteria.
\end{minipage}
\end{table}

Residual normality was therefore flagged for environmental-attitude gain, INS gain, curiosity gain, eagerness gain, and inquisitiveness-composite gain. Homogeneity of variance was flagged for associative empathy, animal-specific curiosity, and the domain-specific curiosity composite. Although additional individual observations exceeded the studentized-residual
or Cook's-distance screening thresholds, these observations were retained because the diagnostic thresholds were used for inspection rather than automatic exclusion.


\section{Aligned-Rank Transform Sensitivity Analyses}
\label{app:art}

For the eight outcomes with a flagged residual-normality or homogeneity-of-variance assumption, aligned-rank transform (ART) analyses were conducted as robustness checks. For each factorial effect, responses were aligned with respect to the other effects, converted to midranks, and analyzed using the same $2\times2$ factorial structure. Only the target effect
for each aligned response was interpreted.

Tables~\ref{tab:app_art1} and~\ref{tab:app_art2} report the comparison between the parametric and ART analyses. The substantive significance conclusion at $\alpha=.05$ was unchanged for every tested effect except the Medium $\times$ Ecosystem interaction for associative empathy. The latter changed from $p=.053$ in the parametric ANOVA to $p=.046$ under ART and is therefore interpreted as method-sensitive rather than robust evidence of moderation. However, the interaction did not survive family-wise Holm correction under either analysis. Table~\ref{tab:holm_art} reports Holm-adjusted ART results across each eight-outcome effect family. ART tests are exploratory robustness analyses and do not replace the primary family-wise-adjusted parametric tests.

\begin{table}[H]
\centering
\caption{ART Sensitivity Analysis: Environmental Attitudes, INS,
Associative Empathy, and Curiosity}
\label{tab:app_art1}
\scriptsize
\setlength{\tabcolsep}{3pt}
\begin{tabular}{llccccc}
\hline
\textbf{Outcome} &
\textbf{Effect} &
\textbf{Param. $F$} &
\textbf{Param. $p$} &
\textbf{ART $F$} &
\textbf{ART $p$} &
\textbf{Same conclusion?} \\
\hline

Environmental-attitude gain
& Medium & 3.45 & .072 & 3.45 & .071 & Yes \\
& Ecosystem & 1.10 & .301 & 0.63 & .431 & Yes \\
& Medium $\times$ Ecosystem & 0.06 & .810 & 0.00 & .979 & Yes \\
\hline

INS gain
& Medium & 5.25 & .028 & 6.12 & .018 & Yes \\
& Ecosystem & 0.02 & .893 & 0.06 & .807 & Yes \\
& Medium $\times$ Ecosystem & 0.16 & .688 & 0.12 & .732 & Yes \\
\hline

Associative empathy
& Medium & 36.04 & $<$.001 & 39.05 & $<$.001 & Yes \\
& Ecosystem & 1.29 & .264 & 1.24 & .274 & Yes \\
& Medium $\times$ Ecosystem & 4.00 & .053 & 4.29 & .046 & \textbf{No} \\
\hline

Curiosity gain
& Medium & 5.88 & .020 & 8.89 & .005 & Yes \\
& Ecosystem & 0.12 & .731 & 1.73 & .197 & Yes \\
& Medium $\times$ Ecosystem & 0.12 & .731 & 1.73 & .197 & Yes \\
\hline
\end{tabular}

\begin{minipage}{0.9\textwidth}
\scriptsize
\textit{Note.} All effects use $df_1=1$ and $df_2=36$. Aligned values were ranked using average ranks (midranks) for ties, with mathematically equivalent aligned values treated as equal. ``Same conclusion?'' indicates whether the significance classification at $\alpha=.05$ is identical for the parametric and ART analyses.
\end{minipage}
\end{table}

\begin{table}[H]
\centering
\caption{ART Sensitivity Analysis: Eagerness and Inquisitiveness Outcomes}
\label{tab:app_art2}
\scriptsize
\setlength{\tabcolsep}{3pt}
\begin{tabular}{llccccc}
\hline
\textbf{Outcome} &
\textbf{Effect} &
\textbf{Param. $F$} &
\textbf{Param. $p$} &
\textbf{ART $F$} &
\textbf{ART $p$} &
\textbf{Same conclusion?} \\
\hline

Eagerness gain
& Medium & 3.26 & .080 & 2.42 & .129 & Yes \\
& Ecosystem & 0.81 & .373 & 0.43 & .515 & Yes \\
& Medium $\times$ Ecosystem & 0.09 & .765 & 0.18 & .678 & Yes \\
\hline

Inquisitiveness-composite gain
& Medium & 4.82 & .035 & 4.98 & .032 & Yes \\
& Ecosystem & 0.11 & .737 & 0.64 & .428 & Yes \\
& Medium $\times$ Ecosystem & 0.11 & .737 & 0.46 & .503 & Yes \\
\hline

Animal-specific curiosity
& Medium & 8.33 & .007 & 7.72 & .009 & Yes \\
& Ecosystem & 0.41 & .525 & 0.31 & .583 & Yes \\
& Medium $\times$ Ecosystem & 0.00 & 1.000 & 0.02 & .895 & Yes \\
\hline

Domain-specific curiosity
& Medium & 10.51 & .003 & 8.88 & .005 & Yes \\
& Ecosystem & 0.04 & .850 & 0.02 & .876 & Yes \\
& Medium $\times$ Ecosystem & 0.58 & .451 & 0.07 & .793 & Yes \\
\hline
\end{tabular}

\begin{minipage}{0.9\textwidth}
\scriptsize
\textit{Note.} All effects use $df_1=1$ and $df_2=36$. Aligned values were assigned average ranks (midranks) for ties. Tiny floating-point differences between mathematically equal aligned values were normalized before ranking. ``Same conclusion?'' compares unadjusted significance at $\alpha=.05$. ART was used as a sensitivity analysis rather than as a replacement for the planned factorial ANOVA.
\end{minipage}
\end{table}

\begin{table}[H]
\centering
\caption{Comparison of primary parametric ANOVA and aligned-rank transform (ART) sensitivity analyses. Holm--Bonferroni adjustment was applied separately
across 13 outcomes per factorial-effect family for the primary ANOVA and eight outcomes per factorial-effect family for ART ($\alpha=.05$).}
\label{tab:holm_art}

\scriptsize
\setlength{\tabcolsep}{4pt}
\begin{tabular}{@{}lcccccc@{}}
\hline
\textbf{Outcome} &
\shortstack{\textbf{Primary ANOVA}\\
            \textbf{Medium Holm $p$}} &
\shortstack{\textbf{ART Medium}\\
            \textbf{raw $p$}} &
\shortstack{\textbf{ART Medium}\\
            \textbf{Holm $p$}} &
\shortstack{\textbf{ART Ecosystem}\\
            \textbf{Holm $p$}} &
\shortstack{\textbf{ART Interaction}\\
            \textbf{Holm $p$}} &
\shortstack{\textbf{Medium-effect}\\
            \textbf{agreement}} \\
\hline

Environmental-attitude gain
& $.215$ & $.071$ & $.143$ & $1.000$ & $1.000$
& Neither \\

INS gain
& $.139$ & $.018$ & $.073$ & $1.000$ & $1.000$
& Neither \\

Associative empathy
& \textbf{$<.001$} & $<.001$ & \textbf{$<.001$}
& $1.000$ & $.364$ & \textbf{Both} \\

Curiosity gain
& $.124$ & $.005$ & \textbf{$.036$}
& $1.000$ & $1.000$ & ART only \\

Eagerness gain
& $.215$ & $.129$ & $.143$
& $1.000$ & $1.000$ & Neither \\

Inquisitiveness-composite gain
& $.139$ & $.032$ & $.096$
& $1.000$ & $1.000$ & Neither \\

Animal-specific curiosity
& $.054$ & $.009$ & \textbf{$.043$}
& $1.000$ & $1.000$ & ART only \\

Domain-specific curiosity
& \textbf{$.028$} & $.005$ & \textbf{$.036$}
& $1.000$ & $1.000$ & \textbf{Both} \\

\hline
\end{tabular}

\par\smallskip
\parbox{0.95\textwidth}{\scriptsize
\textit{Note.} Bold adjusted $p$-values indicate statistical significance at $\alpha=.05$. ``Both'' indicates that the Medium effect remains significant under both the primary parametric ANOVA and ART after Holm correction; ``ART only'' indicates significance only under the corrected ART analysis; and ``Neither'' indicates no corrected significance under either approach. The primary ANOVA correction family comprises 13 Medium-effect tests, whereas
the ART sensitivity family comprises eight. All ART Ecosystem and interaction effects were nonsignificant after correction. The associative-empathy interaction changed from unadjusted ART $p=.046$ to $p_{\mathrm{Holm}}=.364$. ART analyses assess sensitivity of the same substantive hypotheses and are not independent replication.}
\end{table}


\section{Residual Q--Q Plots}
\label{app:qqplots}

\begin{figure}[H]
    \centering
    \begin{tabular}{cccc}
        \includegraphics[page=1,width=0.24\textwidth]
            {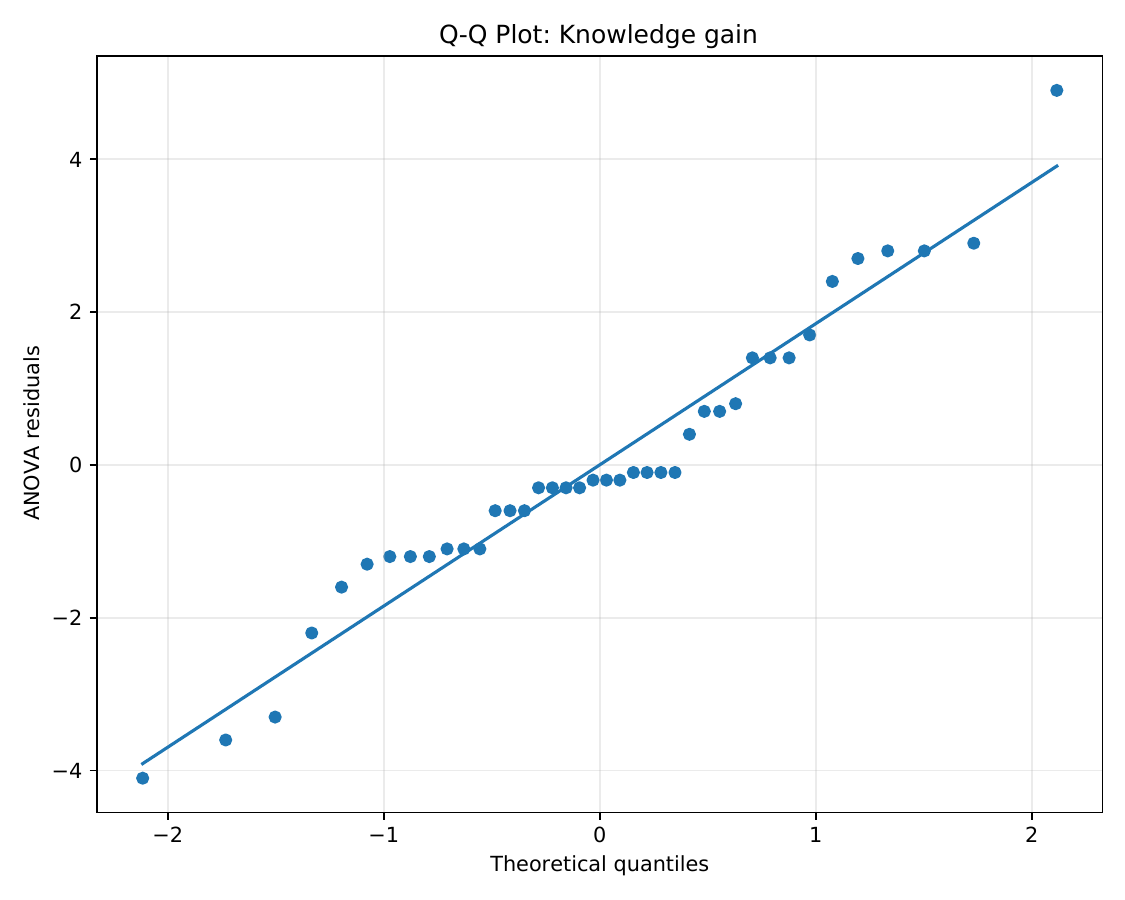} &
        \includegraphics[page=2,width=0.24\textwidth]
            {Referenced/EcoShift_QQ_Plots_All_Main_Outcomes_UPDATED.pdf} &
        \includegraphics[page=3,width=0.24\textwidth]
            {Referenced/EcoShift_QQ_Plots_All_Main_Outcomes_UPDATED.pdf} &
        \includegraphics[page=4,width=0.24\textwidth]
            {Referenced/EcoShift_QQ_Plots_All_Main_Outcomes_UPDATED.pdf} \\
        (a) & (b) & (c) & (d)
    \end{tabular}
    \caption{\textbf{Residual Q--Q plots for learning and environmental outcomes.} Panels show (a) knowledge gain, (b) environmental-attitude gain, (c) perceived environmental awareness, and (d) INS gain.}

    \Description{Four residual Q-Q plots for knowledge gain, environmental-attitude gain, perceived environmental awareness, and INS gain. Points compare observed ANOVA residual quantiles with expected normal quantiles, allowing departures from residual normality to be visually assessed.}
    
    \label{fig:app_qq1}
\end{figure}

\begin{figure}[H]
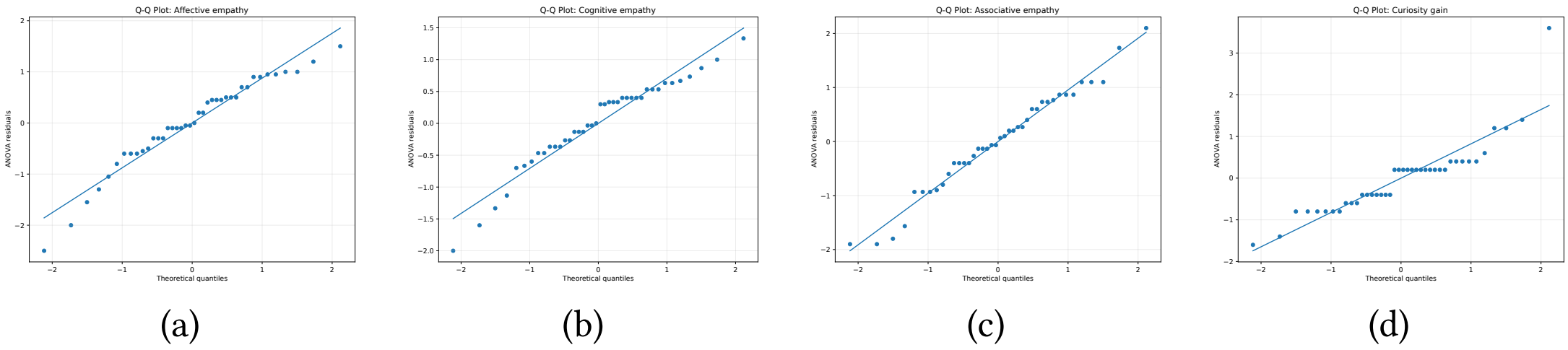

    \centering
    \begin{tabular}{cccc}
        \includegraphics[page=5,width=0.24\textwidth]
            {Referenced/EcoShift_QQ_Plots_All_Main_Outcomes_UPDATED.pdf} &
        \includegraphics[page=6,width=0.24\textwidth]
            {Referenced/EcoShift_QQ_Plots_All_Main_Outcomes_UPDATED.pdf} &
        \includegraphics[page=7,width=0.24\textwidth]
            {Referenced/EcoShift_QQ_Plots_All_Main_Outcomes_UPDATED.pdf} &
        \includegraphics[page=8,width=0.24\textwidth]
            {Referenced/EcoShift_QQ_Plots_All_Main_Outcomes_UPDATED.pdf} \\
        (a) & (b) & (c) & (d)
    \end{tabular}
    \caption{\textbf{Residual Q--Q plots for empathy and curiosity.} Panels show (a) affective empathy, (b) cognitive empathy, (c) associative empathy, and (d) curiosity gain.}

    \Description{Four residual Q-Q plots for affective empathy, cognitive empathy, associative empathy, and curiosity gain. Points compare observed ANOVA residual quantiles with expected normal quantiles.}

    \label{fig:app_qq2}
\end{figure}

\begin{figure}[H]
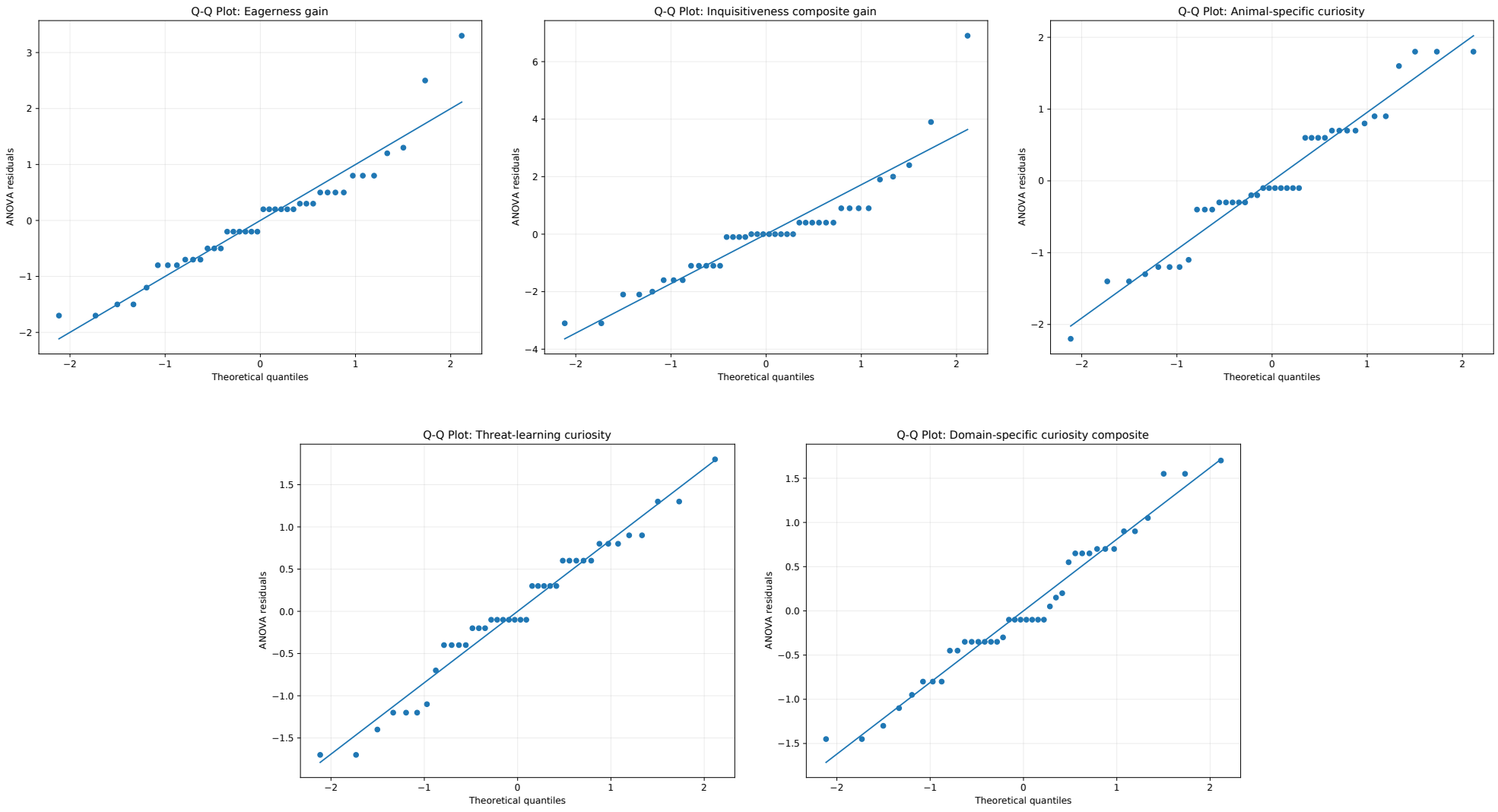

    \centering
    \includegraphics[page=9,width=0.31\textwidth]
        {Referenced/EcoShift_QQ_Plots_All_Main_Outcomes_UPDATED.pdf}
    \includegraphics[page=10,width=0.31\textwidth]
        {Referenced/EcoShift_QQ_Plots_All_Main_Outcomes_UPDATED.pdf}
    \includegraphics[page=11,width=0.31\textwidth]
        {Referenced/EcoShift_QQ_Plots_All_Main_Outcomes_UPDATED.pdf}

    \vspace{2mm}

    \includegraphics[page=12,width=0.31\textwidth]
        {Referenced/EcoShift_QQ_Plots_All_Main_Outcomes_UPDATED.pdf}
    \includegraphics[page=13,width=0.31\textwidth]
        {Referenced/EcoShift_QQ_Plots_All_Main_Outcomes_UPDATED.pdf}

    \caption{\textbf{Residual Q--Q plots for the remaining inquisitiveness outcomes.} Top row: eagerness gain,
    inquisitiveness-composite gain, and animal-specific curiosity. Bottom row: threat-learning curiosity and domain-specific curiosity.}

    \Description{Five residual Q-Q plots for eagerness gain, inquisitiveness-composite gain, animal-specific curiosity, threat-learning curiosity, and domain-specific curiosity. Points compare observed ANOVA residual quantiles with expected normal quantiles.}
    \label{fig:app_qq3}
\end{figure}

Figures~\ref{fig:app_qq1}--\ref{fig:app_qq3} show the residual Q--Q plots used alongside the Shapiro--Wilk statistics in
Table~\ref{tab:app_diagnostics}. The plots were inspected to assess the form and severity of departures from residual normality rather than using the Shapiro--Wilk test as a stand-alone decision rule.

\section{VR Correlations}
\label{app:vr_correlations}

\begin{table}[H]
    \centering
    \caption{Correlation Between Presence and Body Transfer in VR Conditions}
    \small
    \begin{tabular}{lccc}
    \hline
    \textbf{Variables} & \textbf{$r$} & \textbf{$r^2$} & \textbf{$p$} \\
    \hline
    Presence -- Body Transfer & .825 & .680 & $<.001$ \\
    \hline
    \multicolumn{4}{l}{\scriptsize Note: Pearson $r$ computed across VR participants ($N=20$).}
    \end{tabular}
    \label{tab:app_presence_body_transfer_corr}
\end{table}

\begin{table}[H]
    \centering
    \caption{Correlations Between VR Experience Measures and Outcomes}
    \label{tab:correlation_outcomes}
    \small
    \begin{tabular}{llccc}
    \hline
    \textbf{Predictor} & \textbf{Outcome} & \textbf{$r$} & \textbf{$r^2$} & \textbf{$p$} \\
    \hline
    Presence & Affective empathy & .657 & .432 & .002 \\
    Presence & Cognitive empathy & .719 & .517 & $<.001$ \\
    Presence & Associative empathy & .558 & .311 & .011 \\
    Presence & Empathy composite & .682 & .465 & .001 \\
    Presence & INS gain & .509 & .259 & .022 \\
    Presence & Curiosity gain & .410 & .168 & .073 \\
    \hline
    Body Transfer & Affective empathy & .746 & .557 & $<.001$ \\
    Body Transfer & Cognitive empathy & .706 & .499 & $<.001$ \\
    Body Transfer & Associative empathy & .575 & .331 & .008 \\
    Body Transfer & Empathy composite & .710 & .505 & $<.001$ \\
    Body Transfer & INS gain & .555 & .308 & .011 \\
    Body Transfer & Curiosity gain & .428 & .183 & .060 \\
    \hline
    \multicolumn{5}{l}{\scriptsize Note: Pearson $r$ computed across VR participants ($N=20$). $r^2$ indicates shared variance.}
    \end{tabular}
\end{table}   

\begin{table}[H]
\centering
\caption{VR-only exploratory Pearson correlations: original and Holm-adjusted $p$-values ($N=20$; one 13-test family; $\alpha=.05$).}
\label{tab:holm_vr_correlations}
\scriptsize
\setlength{\tabcolsep}{2.5pt}
\begin{tabular}{@{}p{0.19\linewidth}p{0.24\linewidth}ccp{0.18\linewidth}@{}}
\hline
\textbf{Predictor} & \textbf{Outcome} & \textbf{Original $p$} & \textbf{$p_{\mathrm{Holm}}$} & \textbf{Conclusion} \\
\hline
Presence & Body Transfer & $<.0001$ & $\mathbf{.0001}$ & \textbf{Retained} \\
Presence & Affective empathy & $.0016$ & $\mathbf{.0115}$ & \textbf{Retained} \\
Presence & Cognitive empathy & $.0004$ & $\mathbf{.0039}$ & \textbf{Retained} \\
Presence & Associative empathy & $.0106$ & $.0528$ & Lost significance \\
Presence & Empathy composite & $.0009$ & $\mathbf{.0074}$ & \textbf{Retained} \\
Presence & INS gain & $.0220$ & $.0661$ & Lost significance \\
Presence & Curiosity gain & $.0729$ & $.120$ & Not significant \\

\hline
Body Transfer & Affective empathy & $.0002$ & $\mathbf{.0019}$ & \textbf{Retained} \\
Body Transfer & Cognitive empathy & $.0005$ & $\mathbf{.0045}$ & \textbf{Retained} \\
Body Transfer & Associative empathy & $.0080$ & $\mathbf{.0479}$ & \textbf{Retained} \\
Body Transfer & Empathy composite & $.0004$ & $\mathbf{.0045}$ & \textbf{Retained} \\
Body Transfer & INS gain & $.0111$ & $.0528$ & Lost significance \\
Body Transfer & Curiosity gain & $.0601$ & $.120$ & Not significant \\
\hline
\end{tabular}
\par\smallskip
\parbox{\linewidth}{\scriptsize \textit{Note.} Two-sided Pearson correlations were computed from the 20 VR participants using the Presence and Body Transfer item averages and outcome scores from the updated survey dataset. The 13 exploratory correlations, including associations
with the overall empathy composite, were treated as one family for Holm--Bonferroni correction
($\alpha=.05$). Significance conclusions are based on adjusted $p$-values. ``Retained'' denotes
significance before and after correction; ``Lost significance'' denotes an initially significant association that did not survive correction. The overall empathy composite overlaps with its constituent subscales, so these correlations should not be interpreted as independent evidence. }
\end{table}

%% file: 12_ReferencesList.bib
@book{mayer2009multimedia,
    author = {Mayer, Richard E.},
    title = {Multimedia Learning},
    year = {2009},
    edition = {2},
    publisher = {Cambridge University Press}
}

@book{fiorella2019learning,
    author = {Fiorella, Logan and Mayer, Richard E.},
    title = {Learning as a Generative Activity: Eight Learning Strategies That Promote Understanding},
    year = {2015},
    publisher = {Cambridge University Press},
    doi = {10.1017/CBO9781107707085}
}

@article{monroe2007framework,
    author = {Martha C. Monroe and Elaine Andrews and Kelly Biedenweg},
    title = {A Framework for Environmental Education Strategies},
    journal = {Applied Environmental Education \& Communication},
    volume = {6},
    number = {3-4},
    pages = {205--216},
    year = {2008},
    publisher = {Routledge},
    doi = {10.1080/15330150801944416}
}

@inproceedings{cosio2023vr,
    author = {Cosio, Laura D and Buruk, O{\u g}uz 'Oz' and Fern{\'a}ndez Galeote, Daniel and Bosman, Isak De Villiers and Hamari, Juho},
    title = {Virtual and Augmented Reality for Environmental Sustainability: A Systematic Review},
    booktitle = {Proceedings of the 2023 CHI Conference on Human Factors in Computing Systems},
    year = {2023},
    articleno = {6},
    numpages = {23},
    publisher = {Association for Computing Machinery},
    doi = {10.1145/3544548.3581147}
}

@article{pimentel2022wildlife,
    author  = {Pimentel, Daniel and Kalyanaraman, Sri},
    title   = {The effects of embodying wildlife in virtual reality on conservation behaviors},
    journal = {Scientific Reports},
    volume  = {12},
    pages   = {6439},
    year    = {2022},
    doi     = {10.1038/s41598-022-10268-y}
}

@article{ahn2016experiencing,
    author = {Ahn, Sun Joo (Grace) and Bostick, Joshua and Ogle, Elise and Nowak, Kristine L. and McGillicuddy, Kara T. and Bailenson, Jeremy N.},
    title = {Experiencing Nature: Embodying Animals in Immersive Virtual Environments Increases Inclusion of Nature in Self and Involvement with Nature},
    journal = {Journal of Computer-Mediated Communication},
    volume = {21},
    number = {6},
    pages = {399-419},
    year = {2016},
    month = {11},
    issn = {1083-6101},
    doi = {10.1111/jcc4.12173},
    url = {https://doi.org/10.1111/jcc4.12173}
}

@article{spangenberger2024compassion,
    author  = {Spangenberger, Pia and Kr{\"u}ger, Jule M. and Geiger, Sonja M. and Reuth, Georg Felix and Baumann, Lena and Nebel, Steve},
    title   = {Compassion is key: How virtually embodying nature increases connectedness to nature},
    journal = {Journal of Environmental Psychology},
    volume  = {102},
    pages   = {102521},
    year    = {2025},
    doi     = {10.1016/j.jenvp.2025.102521}
}

@misc{zec2017tree,
    author       = {Zec, Milica and Porter, Winslow},
    title        = {{Tree}},
    howpublished = {Immersive VR experience documented by MIT Media Lab},
    year         = {2017},
    url          = {https://www.media.mit.edu/projects/tree/overview/}
}

@article{markowitz2018vr,
    author={Markowitz, David M.  and Laha, Rob  and Perone, Brian P.  and Pea, Roy D.  and Bailenson, Jeremy N. },   
    title={Immersive Virtual Reality Field Trips Facilitate Learning About Climate Change},
    journal={Frontiers in Psychology},
    volume={9},
    year={2018},
    url={https://www.frontiersin.org/journals/psychology/articles/10.3389/fpsyg.2018.02364},
    doi={10.3389/fpsyg.2018.02364},
    issn={1664-1078}
}

@article{plechata2022diet,
  author  = {Plechat{\'a}, Ad{\'e}la and Morton, Thomas and Perez-Cueto, Federico J. A. and Makransky, Guido},
  title   = {A randomized trial testing the effectiveness of virtual reality as a tool for pro-environmental dietary change},
  journal = {Scientific Reports},
  volume  = {12},
  pages   = {14315},
  year    = {2022},
  doi     = {10.1038/s41598-022-18241-5}
}

@article{nelson2020fundraising,
    author = {Nelson, Katherine M. AND Anggraini, Eva AND Schlüter, Achim},
    journal = {PLOS ONE},
    publisher = {Public Library of Science},
    title = {Virtual reality as a tool for environmental conservation and fundraising},
    year = {2020},
    number = {4},
    month = {04},
    volume = {15},
    doi = {10.1371/journal.pone.0223631},
    url = {https://doi.org/10.1371/journal.pone.0223631},
    pages = {e0223631}
}

@article{slater2024timetravel,
    author={Pi, Yuke  and Pan, Xueni  and Slater, Mel  and Świdrak, Justyna },
    title={Embodied time travel in VR: from witnessing climate change to action for prevention},      
    journal={Frontiers in Virtual Reality},      
    volume={5},
    year={2025},
    url={https://www.frontiersin.org/journals/virtual-reality/articles/10.3389/frvir.2024.1499835},
    doi={10.3389/frvir.2024.1499835},
    issn={2673-4192}
}

@article{makransky2021camil,
    author  = {Guido Makransky and Gustav B. Petersen},
    title   = {The Cognitive Affective Model of Immersive Learning (CAMIL): A Theoretical Research-Based Model of Learning in Immersive Virtual Reality},
    journal = {Educational Psychology Review},
    volume  = {33},
    pages   = {937--958},
    year    = {2021},
    doi     = {10.1007/s10648-020-09586-2}
}

@article{sora2022empathy,
    author = {Sora-Domenjó, Carles },
    title={Disrupting the “empathy machine”: The power and perils of virtual reality in addressing social issues},
    journal={Frontiers in Psychology},
    volume={13},
    year={2022},
    doi={10.3389/fpsyg.2022.814565},
    ISSN={1664-1078}
}

@article{ahn2014embodied,
    author = {Sun Joo (Grace) Ahn and Jeremy N. Bailenson and Dooyeon Park},
    title = {Short- and long-term effects of embodied experiences in immersive virtual environments on environmental locus of control and behavior},
    journal = {Computers in Human Behavior},
    volume = {39},
    pages = {235-245},
    year = {2014},
    issn = {0747-5632},
    doi = {https://doi.org/10.1016/j.chb.2014.07.025},
    url = {https://www.sciencedirect.com/science/article/pii/S0747563214003999}
}

@inproceedings{Feijoo2023,
    author = {Higgins, Darragh and McDonnell, Rachel and Normand, Jean-Marie and Fribourg, Rebecca},
    editor = {Hasegawa, Shoichi and Sakata, Nobuchika and Sundstedt, Veronica},
    title = {Priming and personality effects on the Sense of Embodiment for human and non-human avatars in Virtual Reality},
    booktitle = {ICAT-EGVE 2024 - International Conference on Artificial Reality and Telexistence and Eurographics Symposium on Virtual Environments},
    year = {2024},
    publisher = {The Eurographics Association},
    issn = {1727-530X},
    isbn = {978-3-03868-245-5},
    doi = {10.2312/egve.20241357}
}

@inproceedings{Zhang2024,
    author = {Xu, Yao and Ding, Ding and Chen, Yongxin and Li, Zhuying and Xu, Xiangyu},
    title = {iStrayPaws: Immersing in a Stray Animal's World through First-Person VR to Bridge Human-Animal Empathy},
    articleno = {5},
    numpages = {11},
    year = {2024},
    isbn = {9798400705359},
    publisher = {Association for Computing Machinery},
    address = {New York, NY, USA},
    url = {https://doi.org/10.1145/3641825.3687729},
    doi = {10.1145/3641825.3687729},
    booktitle = {Proceedings of the 30th ACM Symposium on Virtual Reality Software and Technology},
    location = {Trier, Germany},
    series = {VRST '24}
}

@article{Markowitz2021,
    title = {Virtual reality and the psychology of climate change},
    journal = {Current Opinion in Psychology},
    volume = {42},
    pages = {60-65},
    year = {2021},
    issn = {2352-250X},
    doi = {https://doi.org/10.1016/j.copsyc.2021.03.009},
    url = {https://www.sciencedirect.com/science/article/pii/S2352250X2100035X},
    author = {David M. Markowitz and Jeremy N. Bailenson}
}

@article{Meissner2024,
    author  = {Mulders, Miriam and Tr{\"a}g, Kristian H. and Kirner, Lara},
    title   = {Go Green: Evaluating an XR Application on Biodiversity in German Secondary School Classrooms},
    journal = {Instructional Science},
    volume  = {53},
    pages   = {429--455},
    year    = {2025},
    doi     = {10.1007/s11251-024-09697-1}
}

@article{Gossa2024,
    author  = {Smith, Pauline and Mann, Janet and Marsh, Abigail},
    title   = {Empathy for Wildlife: The Importance of the Individual},
    journal = {Ambio},
    volume  = {53},
    pages   = {1269--1280},
    year    = {2024},
    doi     = {10.1007/s13280-024-02017-4}
}

@article{Young2018,
    author = {Young, Ashley and Khalil, Kathayoon A. and Wharton, Jim},
    title = {Empathy for Animals: A Review of the Existing Literature},
    journal = {Curator: The Museum Journal},
    volume = {61},
    number = {2},
    pages = {327-343},
    year = {2018},
    doi = {10.1111/cura.12257}
}

@misc{iucn2025pangolin,
    author = {{IUCN SSC Pangolin Specialist Group}},
    title = {Lack of data and reporting gaps hamper global efforts to protect pangolins},
    howpublished = {IUCN Press Release},
    year = {2025},
    note = {\url{https://iucn.org/press-release/202508/lack-data-and-reporting-gaps-hamper-global-efforts-protect-pangolins}}
}

@misc{sharkguardian2024,
    author = {{Shark Guardian}},
    title = {How many sharks are being killed yearly?},
    howpublished = {Shark Guardian},
    year = {2024},
    note = {\url{https://www.sharkguardian.org/how-many-sharks-killed-each-year}}
}

@article{shen2010empathy,
    author = {Lijiang Shen},
    title = {On a Scale of State Empathy During Message Processing},
    journal = {Western Journal of Communication},
    volume = {74},
    number = {5},
    pages = {504--524},
    year = {2010},
    publisher = {Routledge},
    doi = {10.1080/10570314.2010.512278}
}

@incollection{schultz2002ins,
    author="Schultz, P. Wesley",
    editor="Schmuck, Peter and Schultz, Wesley P.",
    title="Inclusion with Nature: The Psychology Of Human-Nature Relations",
    bookTitle="Psychology of Sustainable Development",
    year="2002",
    publisher="Springer US",
    address="Boston, MA",
    pages="61--78",
    isbn="978-1-4615-0995-0",
    doi="10.1007/978-1-4615-0995-0_4",
    url="https://doi.org/10.1007/978-1-4615-0995-0_4"
}

@article{kashdan2018curiosity,
    author = {Todd B. Kashdan and Melissa C. Stiksma and David J. Disabato and Patrick E. McKnight and John Bekier and Joel Kaji and Rachel Lazarus},
    title = {The five-dimensional curiosity scale: Capturing the bandwidth of curiosity and identifying four unique subgroups of curious people},
    journal = {Journal of Research in Personality},
    volume = {73},
    pages = {130-149},
    year = {2018},
    issn = {0092-6566},
    doi = {https://doi.org/10.1016/j.jrp.2017.11.011},
    url = {https://www.sciencedirect.com/science/article/pii/S0092656617301149}
}

@article{schubert2001ipq,
    author = {Schubert, Thomas and Friedmann, Frank and Regenbrecht, Holger},
    title = {The Experience of Presence: Factor Analytic Insights},
    journal = {Presence: Teleoperators and Virtual Environments},
    volume = {10},
    number = {3},
    pages = {266-281},
    year = {2001},
    month = {06},
    doi = {10.1162/105474601300343603}
}

@article{kilteni2012embodiment,
    author = {Kilteni, Konstantina and Groten, Raphaela and Slater, Mel},
    title = {The Sense of Embodiment in Virtual Reality},
    journal = {Presence: Teleoperators and Virtual Environments},
    volume = {21},
    number = {4},
    pages = {373-387},
    year = {2012},
    month = {11},
    doi = {10.1162/PRES_a_00124}
}

@inproceedings{zhou2026wolfborn,
    author = {Zhou, Xingyu and Zhang, He and Han, Yu and Gao, Haichen and Fu, Xinyi and Zhao, Shengdong},
    title = {Wolfborn: Silent Emotional Catharsis and Empathy via Pseudo-Vocalized Embodiment},
    year = {2026},
    isbn = {9798400726323},
    publisher = {Association for Computing Machinery},
    address = {New York, NY, USA},
    url = {https://doi.org/10.1145/3802974.3808033},
    doi = {10.1145/3802974.3808033},
    booktitle = {Companion Publication of the 2026 ACM Designing Interactive Systems Conference},
    pages = {604–607},
    numpages = {4},
    location = {Singapore, Singapore},
    series = {DIS '26 Companion}
}

@article{sanchezvives2005presence,
  author  = {Maria V. Sanchez-Vives and Mel Slater},
  title   = {From Presence to Consciousness Through Virtual Reality},
  journal = {Nature Reviews Neuroscience},
  volume  = {6},
  number  = {4},
  pages   = {332--339},
  year    = {2005},
  doi     = {10.1038/nrn1651}
}

@misc{hu2025mth,
  author        = {Botao "Amber" Hu and Danlin Huang},
  title         = {Designing-with More-than-Human Through Human Augmentation},
  year          = {2025},
  archivePrefix = {arXiv},
  eprint        = {2511.12533},
  doi           = {10.48550/arXiv.2511.12533},
  url           = {https://arxiv.org/abs/2511.12533}
}

@inproceedings{deng2025avatar,
  author    = {Dion Deng and Mila Buji{\'c} and Juho Hamari},
  title     = {How Avatar User Visual Incongruities Impact the Sense of Embodiment in Virtual Reality: A Systematic Review},
  booktitle = {Proceedings of the 31st ACM Symposium on Virtual Reality Software and Technology (VRST '25)},
  year      = {2025},
  articleno = {76},
  numpages  = {12},
  publisher = {Association for Computing Machinery},
  doi       = {10.1145/3756884.3766029}
}

@article{peck2013black,
    author = {Tabitha C. Peck and Sofia Seinfeld and Salvatore M. Aglioti and Mel Slater},
    title = {Putting yourself in the skin of a black avatar reduces implicit racial bias},
    journal = {Consciousness and Cognition},
    volume = {22},
    number = {3},
    pages = {779-787},
    year = {2013},
    issn = {1053-8100},
    doi = {https://doi.org/10.1016/j.concog.2013.04.016},
    url = {https://www.sciencedirect.com/science/article/pii/S1053810013000597}
}

@article{banakou2018Age,
    author ={Banakou, Domna  and Kishore, Sameer  and Slater, Mel},
    title ={Virtually Being Einstein Results in an Improvement in Cognitive Task Performance and a Decrease in Age Bias},
    journal={Frontiers in Psychology},
    volume={9},
    year={2018},
    url={https://www.frontiersin.org/journals/psychology/articles/10.3389/fpsyg.2018.00917},
    doi={10.3389/fpsyg.2018.00917},
    issn={1664-1078}
}

@article{banakou2016black,
    author={Banakou, Domna  and Hanumanthu, Parasuram D. and Slater, Mel },
    title={Virtual Embodiment of White People in a Black Virtual Body Leads to a Sustained Reduction in Their Implicit Racial Bias},
    journal={Frontiers in Human Neuroscience},
    volume={10},
    year={2016},
    url={https://www.frontiersin.org/journals/human-neuroscience/articles/10.3389/fnhum.2016.00601},
    doi={10.3389/fnhum.2016.00601},
    issn={1662-5161}
}

@article{schutte2017empathy,
    author  = {Schutte, Nicola S. and Stilinovi{\'c}, Emma J.},
    title   = {Facilitating Empathy Through Virtual Reality},
    journal = {Motivation and Emotion},
    volume  = {41},
    number  = {6},
    pages   = {708--712},
    year    = {2017},
    doi     = {10.1007/s11031-017-9641-7}
}

@article{martingano2021meta,
    author  = {Alison Jane Martingano and Fernanda Herrera and Sara Konrath},
    title   = {Virtual Reality Improves Emotional but Not Cognitive Empathy: A Meta-Analysis},
    journal = {Technology, Mind, and Behavior},
    volume  = {2},
    number  = {1},
    year    = {2021},
    doi     = {10.1037/tmb0000034}
}

@article{cummings2016presence,
    author = {James J. Cummings and Jeremy N. Bailenson},
    title = {How Immersive Is Enough? A Meta-Analysis of the Effect of Immersive Technology on User Presence},
    journal = {Media Psychology},
    volume = {19},
    number = {2},
    pages = {272--309},
    year = {2016},
    publisher = {Routledge},
    doi = {10.1080/15213269.2015.1015740}
}

@article{slater2010bodytransfer,
    doi = {10.1371/journal.pone.0010564},
    author = {Slater, Mel AND Spanlang, Bernhard AND Sanchez-Vives, Maria V. AND Blanke, Olaf},
    journal = {PLOS ONE},
    publisher = {Public Library of Science},
    title = {First Person Experience of Body Transfer in Virtual Reality},
    year = {2010},
    month = {05},
    volume = {5},
    url = {https://doi.org/10.1371/journal.pone.0010564},
    pages = {e10564},
    number = {5}
}

@inproceedings{bagce2011visuomotor,
    author={Bagce, Hamid F. and Saleh, Soha and Adamovich, Sergei V. and Tunik, Eugene},
    booktitle={2011 Annual International Conference of the IEEE Engineering in Medicine and Biology Society}, 
    title={Visuomotor discordance in virtual reality: Effects on online motor control}, 
    year={2011},
    volume={},
    number={},
    pages={7262-7265},
    doi={10.1109/IEMBS.2011.6091835}
}

@article{caola2018visuomotor,
    author = {Barbara Caola and Martina Montalti and Alessandro Zanini and Antony Leadbetter and Matteo Martini},
    title ={The Bodily Illusion in Adverse Conditions: Virtual Arm Ownership During Visuomotor Mismatch},
    journal = {Perception},
    volume = {47},
    number = {5},
    pages = {477-491},
    year = {2018},
    doi = {10.1177/0301006618758211}
}

@article{seinfeld2020visuomotor,
    author  = {Seinfeld, Sofia and M{\"u}ller, J{\"o}rg},
    title   = {Impact of Visuomotor Feedback on the Embodiment of Virtual Hands
             Detached from the Body},
    journal = {Scientific Reports},
    volume  = {10},
    pages   = {22427},
    year    = {2020},
    doi     = {10.1038/s41598-020-79255-5}
}

@article{kollmuss2002mind,
    author = {Anja Kollmuss and Julian Agyeman},
    title = {Mind the Gap: Why do people act environmentally and what are the barriers to pro-environmental behavior?},
    journal = {Environmental Education Research},
    volume = {8},
    number = {3},
    pages = {239--260},
    year = {2002},
    publisher = {Routledge},
    doi = {10.1080/13504620220145401}
}

@article{bamberg2007meta,
    author = {Sebastian Bamberg and Guido Möser},
    title = {Twenty years after Hines, Hungerford, and Tomera: A new meta-analysis of psycho-social determinants of pro-environmental behaviour},
    journal = {Journal of Environmental Psychology},
    volume = {27},
    number = {1},
    pages = {14-25},
    year = {2007},
    issn = {0272-4944},
    doi = {https://doi.org/10.1016/j.jenvp.2006.12.002},
    url = {https://www.sciencedirect.com/science/article/pii/S0272494406000909},
}

@inproceedings{anand2024guidance,
    author={Bhojan, Anand},
    booktitle={2024 IEEE International Conference on Teaching, Assessment and Learning for Engineering (TALE)}, 
    title={Do Guidance Affect Immersion in Educational VR Simulations?}, 
    year={2024},
    pages={1-8},
    doi={10.1109/TALE62452.2024.10834341}
}

@misc{han_ecoshift_github,
  author       = {Han, Htet Htet June},
  title        = {{EcoShift VR}: Research Software},
  year         = {2026},
  howpublished = {GitHub},
  note         = {Version 1.0.0-paper},
  url          = {https://github.com/June-Han/EcoShift-VR/releases/tag/1.0.0-paper}
}
